\documentclass[aps,twocolumn,
superscriptaddress,
footinbib,
noeprint,
longbibliography,
prb]{revtex4-2}

\usepackage{amsmath,amssymb}
\usepackage{bm}
\usepackage{bbold}          
\usepackage{graphicx}
\usepackage[dvipsnames]{xcolor}
\usepackage[colorlinks=true,linkcolor=blue,citecolor=blue,urlcolor=blue]{hyperref}

\newcommand{\dctwa}{DCTWA}
\newcommand{\Tr}{\operatorname{Tr}}
\newcommand{\diss}{\mathcal{D}}

\begin{document}

\title{Cluster truncated Wigner approximation for open quantum spin systems}

\author{Javad Vahedi}
\email[]{javahedi@gmail.com}
\affiliation{Department of Physics and Earth Sciences and
Department of Computer Science, Constructor University, Bremen 28759, Germany}
\affiliation{Institute of Condensed Matter Theory and Optics, Friedrich-Schiller-University Jena, Max-Wien-Platz 1, 07743 Jena, Germany}

\author{Martin Gärttner}
\affiliation{Institute of Condensed Matter Theory and Optics, Friedrich-Schiller-University Jena, Max-Wien-Platz 1, 07743 Jena, Germany}

\date{\today}

\begin{abstract}
We develop a dissipative cluster truncated Wigner approximation (\dctwa) for open
quantum spin systems described by a Lindblad master equation. Existing open-system
truncated Wigner methods are formulated in terms of single-spin variables. They
become unreliable when strong quantum correlations build up within small groups of
spins, as happens for example for strongly coupled pairs in spatially disordered
ensembles or in dimerized systems. \dctwa{} instead treats groups of spins exactly
and couples different groups semiclassically. The method rests on the observation
that local dissipators act on the cluster phase space as Kronecker products, so the
exact open-system dynamics of an isolated cluster is linear and closed in the
cluster variables. On this basis, we construct both a diffusive unraveling, which
generalizes stochastic dissipative truncated Wigner equations to clusters, and a
quantum-jump unraveling, in which the post-jump state factorizes into the jumped
spin and a conditional state of the remaining cluster. Both reproduce the exact
dynamics of an isolated cluster on average, and all approximations are confined to
the mean-field coupling between clusters. Benchmarks against exact Lindblad dynamics
for coupled-pair and dimerized chains show that grouping strongly interacting spins
into clusters substantially reduces the error compared with single-spin methods.
The jump unraveling proves the more robust choice when clusters are strongly
coupled.
\end{abstract}
\maketitle

\providecommand{\dctwa}{DCTWA}

\section{Introduction}
\label{sec:intro}
Quantum many-body systems coupled to an environment are at the center of current
research in atomic, molecular, and optical physics and in condensed
matter~\cite{Sieberer2016,Sieberer2025,Fazio2025}. In quantum
simulators~\cite{Altman2021} and sensors~\cite{Degen2017}, decay, dephasing, and
incoherent driving act on the same time scales as the interactions, and they shape
relaxation, the build-up and loss of correlations, and the steady states that are
reached. Dissipation can also be used as a resource, for example to prepare
correlated or entangled
states~\cite{Poyatos1996,Kraus2008,Diehl2008,Verstraete2009,Krauter2011,Barreiro2011}
or to stabilize non-equilibrium phases~\cite{Diehl2011,Lee2013,Sieberer2016}
Within the Born--Markov approximation, all of these
situations are described by a Lindblad master
equation~\cite{Gorini1976,Breuer2007,gardiner2000quantum}. Solving it for
large, interacting systems is one of the central open problems of computational
many-body physics~\cite{Weimer2021}.

Exact approaches face severe limitations. The density matrix of $N$ spins has $4^N$
entries. Quantum-trajectory
methods~\cite{Dalibard1992,Dum1992,Molmer1993,Carmichael1993,Plenio1998,Daley2014}
reduce the memory to $2^N$, but they remain restricted to a few tens of spins.
Tensor-network methods~\cite{Vidal2003,schollwoeckDensitymatrixRenormalizationGroup2011,Zaletel2015,Weimer2021}
are efficient for weakly entangled states in one dimension, but they become costly
in higher dimensions and for long-range couplings. Approximate methods that scale to
large systems typically neglect or truncate correlations. Examples are mean-field and
cluster mean-field theory~\cite{Jin2016} and cumulant truncations along quantum
trajectories~\cite{Verstraelen2023}.

Semiclassical phase-space methods offer a complementary route. In the truncated
Wigner approximation (TWA)~\cite{Blakie2008,Polkovnikov2010}, quantum dynamics is
approximated by classical trajectories whose initial conditions are sampled from the
Wigner function. Quantum fluctuations are thereby included at leading order, at a
cost that grows only polynomially with system size and independently of the
interaction range. For spin-$1/2$ systems, the discrete TWA
(DTWA)~\cite{WOOTTERS19871,Schachenmayer2015} samples a discrete phase space and has
become a standard tool for isolated spin systems.

Extending the TWA to open systems is straightforward for bosonic fields, where loss
and gain lead to classical Langevin
equations~\cite{Steel1998,Sinatra2002,Blakie2008,Carusotto2013,Vicentini2018}. For
spins, it is considerably harder. The Wigner--Weyl correspondence produces
higher-order derivative terms, naive truncations yield non-positive diffusion
matrices~\cite{Mink2022}, and the discrete phase space has no differential structure
on which a Fokker--Planck equation could be built. Two families of solutions have
emerged in recent years.
\begin{itemize}
    \item \emph{Diffusive unravellings} replace the deterministic mean-field flow by
        stochastic differential equations. Huber, Rey, and Rabl introduced a
        dissipative DTWA, in which each classical spin follows a stochastic process
        that reproduces the decay of coherences and populations while approximately
        preserving its length~\cite{Huber2022}. This made it possible to simulate
        spin squeezing and cavity-QED models with $10^5$ two-level systems, building
        on phase-space methods for collective spins~\cite{Huber2021}. Mink and
        coauthors derived exact stochastic equations for dephasing, losses, and
        incoherent driving by embedding the discrete phase space in a continuous
        one~\cite{Mink2022}, and extended the approach to collective radiative
        processes~\cite{Mink2023}. A Keldysh path-integral formulation on the
        continuous SU(2) phase space recovers these stochastic equations from first
        principles and provides a systematic starting point for corrections beyond
        the semiclassical limit~\cite{Noel2026}. Further formulations include
        discrete phase-space methods for dissipative SU($\mathcal N$)
        spins~\cite{Nagao2022} and a general dissipative TWA for
        spins~\cite{Hosseinabadi2025}.
  \item \emph{Jump unravellings} keep a deterministic flow between discrete events.
        Singh and Weimer combined the DTWA with the quantum-jump formalism. Their
        method is exact in the non-interacting limit and in the limit of classical
        rate equations, and it captures the critical behavior of the dissipative
        Ising model beyond mean-field theory~\cite{Singh2022}.
\end{itemize}

With the exception of the SU($\mathcal N$) approach of Ref.~\cite{Nagao2022}, all
open-system TWA methods are formulated in terms of single-spin variables, with every
interaction decoupled at the mean-field level along each trajectory. This is a
controlled approximation when each spin couples weakly to many others. It fails when
the dynamics is dominated by a few strongly coupled spins, because the correlations
that build up inside such a group cannot be represented by single-spin variables. The
simplest example is an isolated pair of spins with a flip-flop coupling. Already for
this two-body problem, single-spin TWA misses the coherent exchange dynamics, and
dissipation does not cure this. The situation is generic. Strongly coupled pairs and
small clusters dominate the dynamics of spatially disordered systems, such as
magnetic impurities in doped semiconductors, randomly placed Rydberg atoms, and
dipolar molecules~\cite{Anderson1958,MOTT1976,Sharma2013,Yan2013,Zeiher2017,KETTEMANN2023}.
They also arise in dimerized lattices and in systems with strong short-range
interactions. For isolated systems, the cluster TWA (cTWA)~\cite{Wurtz2018} resolves
this problem by treating groups of spins exactly and coupling different groups
semiclassically. With a suitable choice of clusters, for instance by strong-disorder
renormalization-group (RG) pairing, cTWA becomes essentially exact in the
strong-coupling regime~\cite{Adrian2024}. A cluster formulation of the TWA for
\emph{open} systems has, however, been lacking.

In this work, we develop such a method, the dissipative cluster truncated Wigner
approximation (\dctwa), illustrated in Fig.~\ref{fig:schematic}. It rests on a simple structural property: a local Lindblad
dissipator acts on the phase space of a cluster as a Kronecker product of a
single-spin generator with identities. The exact open-system dynamics of an isolated
cluster is therefore linear and closed in the cluster variables. On top of this
property, we construct both types of unravelling.
\begin{enumerate}
  \item A \emph{diffusive} \dctwa{} generalizes the stochastic equations of
        Ref.~\cite{Huber2022} to clusters of arbitrary size. Dephasing is treated as
        an exact random unitary. For decay, we show that the longitudinal second
        moment is reproduced exactly, and that independent transverse and
        longitudinal noise avoids spurious single-spin correlations.
  \item A \emph{quantum-jump} \dctwa{} generalizes Ref.~\cite{Singh2022} to clusters.
        It uses the fact that the state after a jump is a product of the affected spin
        and a conditional state of the remaining cluster, which combines naturally
        with discrete product sampling. We also identify a bias that arises because
        discrete phase-point operators are not positive, and we remove it with a
        signed-weight unravelling.
\end{enumerate}
Both unravellings reproduce the exact Lindblad dynamics of an isolated cluster on
average. All approximations are confined to the mean-field coupling between
clusters, as in the closed-system cTWA, so the accuracy can be improved
systematically through the size and choice of the clusters.

We test \dctwa{} on a hierarchy of benchmarks with exact Lindblad solutions,
designed to isolate the different sources of error.
\begin{itemize}
  \item For an isolated pair, \dctwa{} is exact within Monte Carlo noise for both
        decay and dephasing. The single-spin open-system DTWA, in both its jump and
        diffusive forms, misses the amplitude and, for anisotropic couplings, also
        the frequency of the exchange oscillations.
  \item For weakly coupled pairs and for dimerized XX chains, where the dimerization
        tunes the strength of the coupling between clusters, clusters aligned with
        the strong bonds reduce the error by a large factor, while clusters that cut
        them give no improvement over single spins.
  \item In disordered long-range chains, RG clusters capture both the local
        dynamics and the R\'enyi entropy of the strongly coupled pairs, which
        single-spin methods miss.
  \item The benchmarks also reveal a difference between the two unravellings. The
        diffusive one is the more accurate at weak dissipation or for weakly coupled
        clusters, but it biases intra-cluster correlators when strongly coupled
        clusters meet strong dissipation, where the jump unravelling remains
        reliable.
\end{itemize}

The remainder of the paper is organized as follows. Section~\ref{sec:ctwa} reviews the
cTWA for closed systems and the discrete cluster sampling. Section~\ref{sec:dctwa}
develops the \dctwa{} formalism, including the lifting lemma, the diffusive
unravelling (Sec.~\ref{sec:dctwa-sde}), and the quantum-jump unravelling
(Sec.~\ref{sec:dctwa-jump}). Section~\ref{sec:benchmarks} presents the benchmarks,
and Sec.~\ref{sec:conclusion} concludes with an outlook.

\providecommand{\Tr}{\operatorname{Tr}}

\section{Cluster truncated Wigner approximation}
\label{sec:ctwa}

We first review the truncated Wigner approximation for isolated spin systems in the
form that we extend to open systems in Sec.~\ref{sec:dctwa}. We consider $N$ spins
$1/2$ with the general two-body Hamiltonian
\begin{equation}
  H=\sum_\nu\tfrac12\,\bm h_\nu\!\cdot\!\bm\sigma_\nu
    +\sum_{\nu<\mu}J^{ab}_{\nu\mu}\,\sigma^a_\nu\sigma^b_\mu ,
  \label{eq:H}
\end{equation}
where $a,b\in\{x,y,z\}$ are summed over. This form includes the disordered,
long-range, and dimerized XX and XXZ models studied in Sec.~\ref{sec:benchmarks}.

\subsection{Truncated Wigner approximation}
\label{sec:ctwa-twa}

Phase-space methods represent the density matrix by a quasiprobability distribution,
the Wigner function $W$, and every operator $O$ by its Weyl symbol $O_W$, such that
$\langle O\rangle(t)=\int d\bm x\,W(\bm x,0)\,O_W(\bm x,t)$~\cite{Wigner1932,Moyal1949,Polkovnikov2010}.
The exact evolution of the Weyl symbols is generated by the Moyal bracket. In the
truncated Wigner approximation (TWA), the Moyal bracket is replaced by its leading
term, the Poisson bracket. Each phase-space point then evolves along a classical
trajectory, and quantum fluctuations enter through the distribution of initial
conditions~\cite{Polkovnikov2010,Blakie2008}. The TWA is exact for Hamiltonians that
are at most quadratic in the canonical variables, and it captures the leading quantum
corrections to the classical dynamics otherwise.

For spin-$1/2$ systems, the natural phase-space variables are the expectation values
of the Pauli matrices. In the discrete truncated Wigner approximation
(DTWA)~\cite{Schachenmayer2015}, the continuous phase space is replaced by the discrete
phase space of Wootters~\cite{WOOTTERS19871}. For a single spin, it consists of the
four phase points $\alpha$ with phase-point operators
\begin{equation}
  A_\alpha=\tfrac12\bigl(\mathbb 1+\bm r_\alpha\cdot\bm\sigma\bigr),
  \label{eq:wootters}
\end{equation}
where $\bm r_{(0,0)}=(1,1,1)$, $\bm r_{(0,1)}=(-1,-1,1)$, $\bm r_{(1,0)}=(1,-1,-1)$,
and $\bm r_{(1,1)}=(-1,1,-1)$. The discrete Wigner function
$w_\alpha=\frac12\Tr(\rho A_\alpha)$ is a quasiprobability distribution. For
eigenstates of $\sigma^z$ it is non-negative and can be sampled directly. For
$|{\downarrow}\rangle$, for example, $w_{(1,0)}=w_{(1,1)}=\frac12$ and
$w_{(0,0)}=w_{(0,1)}=0$, so that $r^z=-1$ while $r^x=\pm1$ and $r^y=\pm1$. Averaging
over the two equivalent choices of discrete phase space removes the correlation
between $r^x$ and $r^y$ within one phase-point set. The transverse components are
then drawn independently with equal probability~\cite{Schachenmayer2015}. Each sample
is propagated with the classical mean-field equations
$\dot{\bm s}_\nu=\bm h^{\rm eff}_\nu\times\bm s_\nu$, where
$h^{{\rm eff},a}_\nu=h^a_\nu+2\sum_{\mu\neq\nu}J^{ab}_{\nu\mu}s^b_\mu$. Although every
trajectory follows mean-field dynamics, the average over the fluctuating initial
conditions builds up quantum correlations beyond mean-field
theory~\cite{Schachenmayer2015}.

The DTWA treats every interaction at the mean-field level along each trajectory. It
is therefore accurate when each spin couples to many others with comparable
strength. It fails when the dynamics is dominated by a few strongly coupled spins.
For a single pair with a flip-flop coupling $J(\sigma^x_1\sigma^x_2+\sigma^y_1\sigma^y_2)$,
for instance, the exact dynamics consists of the coherent exchange
$|{\uparrow\downarrow}\rangle\leftrightarrow|{\downarrow\uparrow}\rangle$. This is a
genuine two-body process that single-spin variables can only mimic through the
polarized states $|{\uparrow\uparrow}\rangle$ and $|{\downarrow\downarrow}\rangle$,
which leads to incorrect amplitudes and, for anisotropic couplings, incorrect
frequencies~\cite{Adrian2024}.

\subsection{Cluster phase space}
\label{sec:ctwa-cluster}

The cluster TWA (cTWA)~\cite{Wurtz2018} removes this limitation by enlarging the set of
classical variables. We partition the spins into disjoint clusters $C$ of $n_C$ spins
and set $D_C=2^{n_C}$. On each cluster we use the Pauli-string basis
\begin{equation}
  P_\mu=\sigma^{\mu_1}\otimes\cdots\otimes\sigma^{\mu_{n_C}},\qquad
  \mu\in\{0,x,y,z\}^{n_C},
\end{equation}
with $\sigma^0=\mathbb 1$ and $\Tr(P_\mu P_\nu)=D_C\delta_{\mu\nu}$. The strings form a
basis of the Lie algebra $\mathfrak{su}(D_C)$, with real and totally antisymmetric
structure constants defined by
\begin{equation}
  [P_\mu,P_\nu]=i\sum_\lambda f_{\mu\nu\lambda}P_\lambda,\quad
  f_{\mu\nu\lambda}=\frac{1}{iD_C}\Tr\bigl([P_\mu,P_\nu]P_\lambda\bigr).
  \label{eq:structure}
\end{equation}
Every string, including the correlators of different spins within the cluster, is
assigned a classical variable $x_\mu$. A trajectory therefore carries $4^{n_C}$ real
numbers per cluster, collected in the vector $\bm x_C=(x_\mu)$. Equivalently, it
carries the cluster phase-point operator
\begin{equation}
  X_C=\frac{1}{D_C}\sum_\mu x_\mu P_\mu ,\qquad x_\mu=\Tr(P_\mu X_C).
  \label{eq:phasepoint}
\end{equation}
The component $x_0=\Tr X_C$ is the norm of the phase-point operator. It equals one in
closed systems and becomes a dynamical variable in the quantum-jump unravelling of
Sec.~\ref{sec:dctwa-jump}.

The Weyl symbol of a product of operators acting on different clusters is the product
of their symbols. Operators acting within one cluster are represented exactly, as
linear functions of the cluster variables. The Weyl symbol of the Hamiltonian
\eqref{eq:H} is thus linear in the variables of each cluster, with intra-cluster terms
$J^{ab}_{\nu\mu}\sigma^a_\nu\sigma^b_\mu\mapsto J^{ab}_{\nu\mu}x_{ab}$ and inter-cluster
terms mapped to products of single-spin variables of different clusters. The
classical equations of motion follow from the Lie--Poisson bracket
$\{x_\mu,x_\nu\}=\sum_\lambda f_{\mu\nu\lambda}x_\lambda$~\cite{Wurtz2018}:
\begin{equation}
  \dot x_\mu=\sum_{\nu\lambda}f_{\mu\nu\lambda}\,
  \frac{\partial H_W}{\partial x_\nu}\,x_\lambda .
  \label{eq:ctwa-eom}
\end{equation}

For cluster $C$, the gradient $\partial H_W/\partial x_\nu$ is the expansion
coefficient of the effective cluster Hamiltonian
\begin{equation}
  H^{\rm MF}_C = H_C + \sum_{\nu\in C} F^a_\nu\,\sigma^a_\nu ,\qquad
  F^a_\nu = \sum_{\mu\notin C} J^{ab}_{\nu\mu}\, m^b_\mu ,
  \label{eq:HMF}
\end{equation}
where $H_C$ contains all terms of Eq.~\eqref{eq:H} acting within $C$, and $m^b_\mu$
denotes the single-spin variable of spin $\mu$ in its own cluster. Inside a cluster,
the dynamics is therefore treated exactly, and only the couplings between clusters
are decoupled along each trajectory. Equation~\eqref{eq:ctwa-eom} is linear in the
variables of cluster $C$, with a matrix that depends on time through the mean fields:
\begin{equation}
  \begin{aligned}
  \dot{\bm x}_C\big|_H &= \mathsf G_C\,\bm x_C,\\
  (\mathsf G_C)_{\mu\nu}&=\frac{1}{D_C}\Tr\!\bigl(P_\mu\,(-i)[H^{\rm MF}_C,P_\nu]\bigr).
  \end{aligned}
  \label{eq:GH}
\end{equation}
Using the total antisymmetry of $f_{\mu\nu\lambda}$, one verifies that
$(\mathsf G_C)_{\mu\lambda}=\sum_\nu f_{\mu\nu\lambda}\,\partial H_W/\partial x_\nu$, so
Eqs.~\eqref{eq:ctwa-eom} and \eqref{eq:GH} are identical. The matrix $\mathsf G_C$ is
antisymmetric, so the coherent flow conserves $|\bm x_C|^2=\sum_\mu x_\mu^2$ on every
trajectory.

Two limits make the role of the clusters explicit. For clusters of size one,
Eq.~\eqref{eq:ctwa-eom} reduces to the DTWA. If a single cluster contains all spins,
$H_W$ is linear, Eq.~\eqref{eq:GH} is the Heisenberg equation for all Pauli strings,
and the method is exact. Between these limits, the error originates solely from
the mean-field treatment of the couplings between clusters. It can be reduced
systematically by increasing the cluster size at the expense of increasing computational complexity. For clusters of $n$ spins, the number
of variables grows as $(N/n)\,4^{n}$, and the cost per time step as $(N/n)\,16^{n}$
for the cluster-internal part.

\subsection{Initial conditions}
\label{sec:ctwa-sampling}

The cluster variables must be sampled such that the trajectory averages reproduce the
initial expectation values of all strings. Wurtz \emph{et al.} proposed Gaussian
sampling with the exact first and second moments~\cite{Wurtz2018}. For product
initial states, a discrete alternative follows directly from the DTWA. Each spin is
sampled independently as described above, and the cluster variables are set to the
products
\begin{equation}
  x_\mu(0)=\prod_{\nu\in C} r^{\mu_\nu}_\nu ,\qquad
  \bm r_\nu=(1,r^x_\nu,r^y_\nu,r^z_\nu),
  \label{eq:product-sampling}
\end{equation}
with $r^0_\nu\equiv1$~\cite{Adrian2024}. Since the spins are sampled independently,
$\overline{x_\mu(0)}=\prod_{\nu\in C}\langle\sigma^{\mu_\nu}_\nu\rangle=\langle P_\mu\rangle$
holds for every string, and the same factorization holds for products of variables of
different clusters. The discrete sampling thus reproduces all moments of a product
state, not only the first two, and it reduces the statistical noise compared with
Gaussian sampling~\cite{Adrian2024}. Each sample corresponds to a cluster phase-point
operator $X_C$ that is a tensor product of single-spin phase-point operators. As for
single spins, these operators are Hermitian with unit trace but not positive. This
fact becomes relevant for the quantum-jump unravelling in Sec.~\ref{sec:dctwa-jump}.

\subsection{Choice of clusters}
\label{sec:ctwa-clusters}

The accuracy of cTWA depends strongly on how the spins are grouped~\cite{Adrian2024}.
The natural choice for regular systems, clusters of consecutive spins, is not
optimal when the couplings are inhomogeneous. If a strong bond is cut by the cluster
boundary, it is treated at the mean-field level, and the method is then no better than
the DTWA. Following the strong-disorder renormalization group, we therefore construct
the clusters by RG pairing:
\begin{enumerate}
  \item among all spins that are not yet assigned, find the pair with the largest
        coupling $|J_{\nu\mu}|$;
  \item group this pair into a cluster;
  \item repeat until all spins are assigned.
\end{enumerate}
For bond-disordered Heisenberg chains with power-law interactions, clusters of two
spins chosen in this way yield essentially exact results in the regime of strong
disorder. They outperform clusters of consecutive spins even for weak disorder and
very long-range interactions~\cite{Adrian2024}. The same principle, namely that the
strongest couplings should lie inside the clusters, guides the choice of clusters for
the open systems studied below. There, dissipation adds a further reason to keep
strongly coupled spins together: the post-jump state of a cluster depends on the
correlations within it (Sec.~\ref{sec:dctwa-jump}).

\providecommand{\dctwa}{DCTWA}
\providecommand{\Tr}{\operatorname{Tr}}
\providecommand{\diss}{\mathcal{D}}

\section{Dissipative cluster truncated Wigner approximation: \dctwa}
\label{sec:dctwa}

\begin{figure*}[t]
  \includegraphics[width=\textwidth]{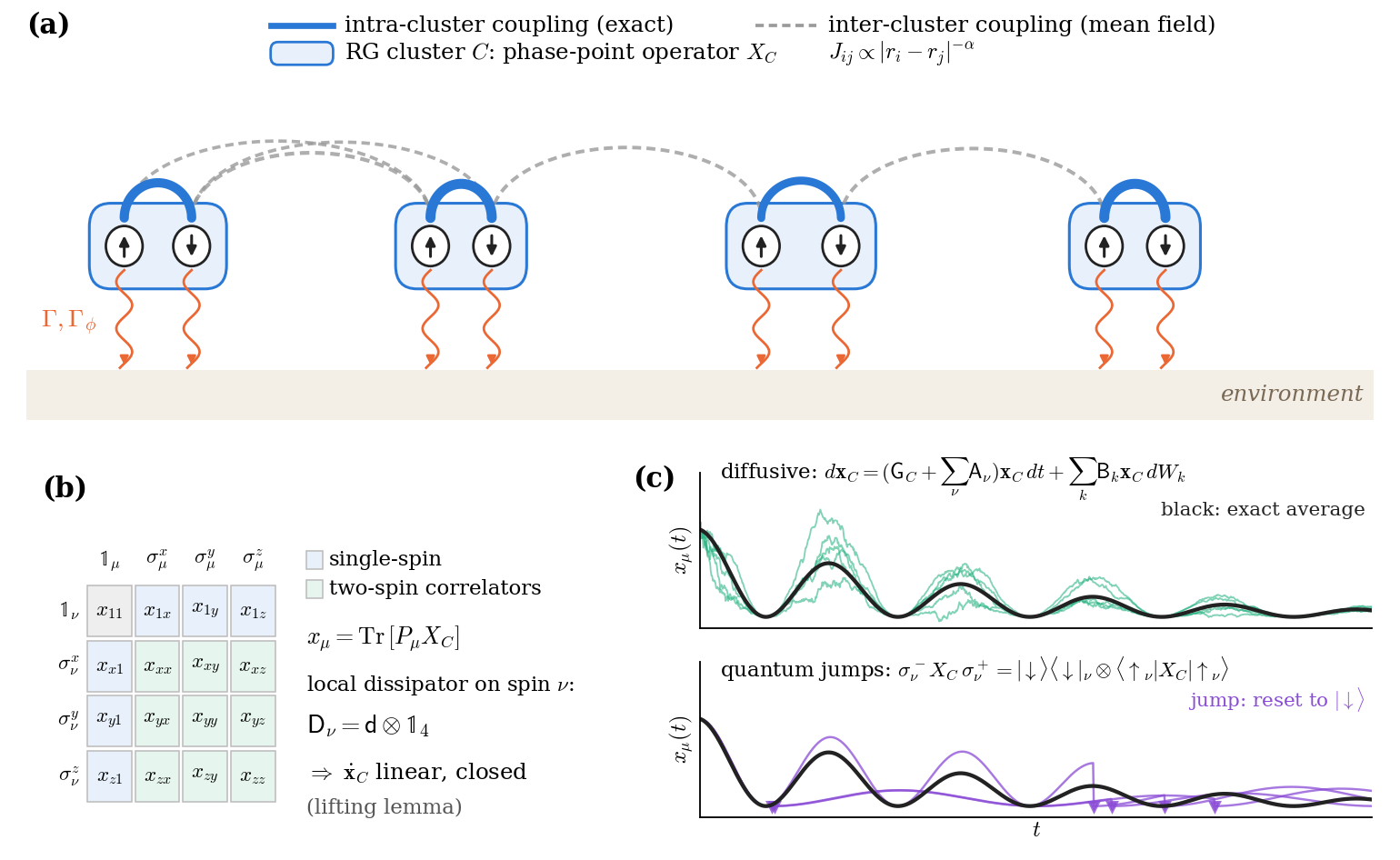}
  \caption{Schematic of \dctwa.
  (a) Spins at random positions with couplings $J_{ij}\propto|r_i-r_j|^{-\alpha}$,
  grouped into clusters by RG pairing. Couplings within a cluster (solid) are
  treated exactly through the cluster phase-point operator $X_C$. Couplings between
  clusters (dashed; only neighboring clusters shown) are decoupled at the mean-field
  level along each trajectory. Every spin is coupled to an environment that causes
  decay ($\Gamma$) and dephasing ($\Gamma_\phi$).
  (b) Phase space of a pair cluster: the sixteen Pauli-string variables $x_\mu$,
  comprising single-spin variables and two-spin correlators. A local dissipator acts
  as $\mathsf D_\nu=\mathsf d\otimes\mathbb 1_4$, so the exact open-system dynamics
  of an isolated cluster is linear and closed (lifting lemma).
  (c) The two unravellings, with illustrative trajectories of one cluster variable.
  In the diffusive unravelling, every trajectory carries multiplicative noise. In the
  quantum-jump unravelling, a deterministic no-jump flow is interrupted by jumps that
  reset the decayed spin to $|{\downarrow}\rangle$ and leave the rest of the cluster
  in its conditional state. Both average to the exact dynamics of an isolated
  cluster (black), the jump unravelling in its signed-weight form.} 
  \label{fig:schematic}
\end{figure*}

We consider spin-$1/2$ systems whose dynamics is governed by the
Gorini--Kossakowski--Sudarshan--Lindblad (GKSL) master
equation~\cite{Gorini1976,Breuer2007}
\begin{equation}
  \dot\rho = -i[H,\rho] + \sum_k \gamma_k\, \diss[L_k]\rho ,
  \label{eq:gksl}
\end{equation}
with the dissipator $\diss[L]\rho = L\rho L^\dagger - \tfrac12\{L^\dagger L,\rho\}$,
jump operators $L_k$, and rates $\gamma_k$. We treat the following channels:
\begin{itemize}
  \item local decay, $L=\sigma_\nu^-$ with rate $\Gamma$;
  \item local incoherent pumping, $L=\sigma_\nu^+$ with rate $\gamma_\uparrow$;
  \item local dephasing, $L=\sigma_\nu^z$ with rate $\Gamma_\phi/2$, so that
        coherences decay at rate $\Gamma_\phi$;
  \item collective dephasing, $L=S^z=\frac12\sum_\nu\sigma^z_\nu$ with rate
        $2\Gamma_\phi^{C}$.
\end{itemize}
In components,
\begin{align}
  \mathcal L_{\rm decay}\rho &= \frac{\Gamma}{2}\sum_\nu
     \bigl(2\sigma_\nu^-\rho\,\sigma_\nu^+ - \sigma_\nu^+\sigma_\nu^-\rho
           - \rho\,\sigma_\nu^+\sigma_\nu^-\bigr), \label{eq:Ldecay}\\
  \mathcal L_{\rm deph}\rho &= \frac{\Gamma_\phi}{2}\sum_\nu
     \bigl(\sigma_\nu^z\rho\,\sigma_\nu^z-\rho\bigr), \label{eq:Ldeph}\\
  \mathcal L^{C}_{\rm deph}\rho &= \Gamma_\phi^{C}\bigl(2S^z\rho S^z-(S^z)^2\rho-\rho (S^z)^2\bigr).
  \label{eq:LdephC}
\end{align}

We first set up the cluster phase space and establish a property of local
dissipators on it, the lifting lemma, on which everything else rests. We then
construct two unravellings of Eq.~\eqref{eq:gksl}. The diffusive unravelling
(Sec.~\ref{sec:dctwa-sde}) generalizes Ref.~\cite{Huber2022}, and the
quantum-jump unravelling (Sec.~\ref{sec:dctwa-jump}) generalizes
Ref.~\cite{Singh2022}.

\paragraph{Cluster phase space.}
We use the cluster phase space of Sec.~\ref{sec:ctwa-cluster}. Each trajectory
carries, for every cluster $C$, the vector $\bm x_C$ of Pauli-string variables or,
equivalently, the phase-point operator $X_C$ of Eq.~\eqref{eq:phasepoint}. Initial
conditions are drawn with the discrete product sampling of
Eq.~\eqref{eq:product-sampling}, and the coherent dynamics is generated by the
mean-field cluster Hamiltonian, Eqs.~\eqref{eq:HMF} and \eqref{eq:GH}. In the
quantum-jump unravelling, the mean fields are evaluated with the normalized variables
$x_\mu/x_0$. For later use we define the generator of a rotation of spin $\nu$ about
axis $a$,
$(\mathsf K^a_\nu)_{\mu\mu'}=D_C^{-1}\Tr\!\bigl(P_\mu(-i)[\sigma^a_\nu/2,P_{\mu'}]\bigr)$,
so that a field term $\frac12 h\sigma^a_\nu$ contributes $h\,\mathsf K^a_\nu$ to
$\mathsf G_C$.

\paragraph{Lifting lemma.}
Let $\diss^\dagger[L](O)=L^\dagger OL-\frac12\{L^\dagger L,O\}$ denote the adjoint
dissipator. For the single-spin channels of Eq.~\eqref{eq:gksl}, it maps the basis
$(\sigma^0,\sigma^x,\sigma^y,\sigma^z)$ linearly onto itself. In the convention
$\dot{\bm x}=\mathsf d\,\bm x$, with $\bm x=(x^0,x,y,z)$, one finds
\begin{equation}
  \begin{aligned}
  \mathsf d_{\downarrow}&=\Gamma
  \begin{pmatrix}0&0&0&0\\0&-\tfrac12&0&0\\0&0&-\tfrac12&0\\-1&0&0&-1\end{pmatrix},\\
  \mathsf d_{\uparrow}&=\gamma_\uparrow
  \begin{pmatrix}0&0&0&0\\0&-\tfrac12&0&0\\0&0&-\tfrac12&0\\1&0&0&-1\end{pmatrix},\\
  \mathsf d_{\phi}&=\Gamma_\phi\,{\rm diag}(0,-1,-1,0),
  \end{aligned}
  \label{eq:dmatrices}
\end{equation}
for decay, pumping, and local dephasing, respectively. Thus $\dot z=-\Gamma(z+x^0)$
for decay and $\dot z=-\gamma_\uparrow(z-x^0)$ for pumping. If $L$ acts only on
spin $\nu\in C$, then $L^\dagger(A_\nu\otimes B)L=(L^\dagger A_\nu L)\otimes B$ and
$\{L^\dagger L,A_\nu\otimes B\}=\{L^\dagger L,A_\nu\}\otimes B$, and therefore
\begin{equation}
  \diss^\dagger[L_\nu](P_\mu)=\sum_{b}\,(\mathsf d)_{\mu_\nu b}\;P_{\mu[\nu\to b]},
  \label{eq:lifting}
\end{equation}
i.e., the lifted generator is the Kronecker product
\begin{equation}
  \mathsf D_\nu=\mathbb 1_4\otimes\cdots\otimes\underbrace{\mathsf d}_{\nu}\otimes\cdots\otimes\mathbb 1_4 ,
  \label{eq:liftingkron}
\end{equation}
where $\mu[\nu\to b]$ is the string $\mu$ with its entry at site $\nu$ replaced by
$b$. Every local dissipator therefore acts on the cluster phase space as a
Kronecker product with identities. For a single isolated cluster, the exact
Lindblad evolution of the Pauli-string expectation values reads
\begin{equation}
  \dot{\bm x}_C=\Bigl(\mathsf G_C+\sum_{\nu\in C}\mathsf D_\nu\Bigr)\bm x_C ,
  \label{eq:exactlinear}
\end{equation}
which is linear and closed. 
Collective dephasing is not local, but its adjoint generator is the quadratic form
$\Gamma_\phi^{C}\bigl(\sum_\nu\mathsf K^z_\nu\bigr)^2$ in the rotation generators.
Restricted to one cluster, it adds
$\Gamma_\phi^{C}\bigl(\sum_{\nu\in C}\mathsf K^z_\nu\bigr)^2$ to
Eq.~\eqref{eq:exactlinear}, which remains linear and closed. Its terms that couple
different clusters are discussed in Sec.~\ref{sec:dctwa-sde}.
Both unravellings below are constructed such that their trajectory average
reproduces Eq.~\eqref{eq:exactlinear} exactly; for the quantum-jump unravelling,
this holds for the signed-weight form of Sec.~\ref{sec:dctwa-jump}. 
All approximations of \dctwa{} are therefore confined to the mean-field coupling
between clusters, exactly as in the closed-system cTWA.

\subsection{Stochastic (diffusive) unravelling}
\label{sec:dctwa-sde}

In the diffusive unravelling, each trajectory obeys an It\^o stochastic
differential equation that is linear in its own cluster variables,
\begin{equation}
  d\bm x_C=\Bigl(\mathsf G_C+\sum_{\nu\in C}\mathsf A_\nu\Bigr)\bm x_C\,dt
          +\sum_{\nu\in C}\sum_{k}\mathsf B_{\nu,k}\,\bm x_C\,dW_{\nu,k},
  \label{eq:sde-general}
\end{equation}
with $\langle dW_{\nu,k}\,dW_{\mu,l}\rangle=c_{kl}\,\delta_{\nu\mu}\,dt$,
where $\mathsf A_\nu$ and $\mathsf B_{\nu,k}$ are lifted single-spin matrices
$\mathsf a$ and $\mathsf b_k$ in the sense of Eq.~\eqref{eq:lifting}. Because the
It\^o increments have zero mean and the equation is linear, the trajectory average
obeys $d\langle\bm x_C\rangle/dt=(\mathsf G_C+\sum_\nu\mathsf A_\nu)\langle\bm x_C\rangle$.
Choosing $\mathsf a=\mathsf d$ for every channel therefore makes the method exact
for an isolated cluster, independently of the noise matrices.

The noise is not needed to fix the mean. It supplies the fluctuations that
compensate the deterministic damping along each trajectory. Without noise, the
classical spins shrink, the trajectory-to-trajectory spread that carries the
correlations between clusters collapses too quickly, and the interactions are
artificially suppressed~\cite{Huber2022} (App.~\ref{app:lifting}). The noise matrices
are therefore chosen to conserve the length of the classical spins as far as
possible and to reproduce the single-spin second moments.

\paragraph{Dephasing.}
Dephasing admits an exact random-unitary unravelling,
$H_{\rm fluc}(t)=\frac12\sum_\nu\xi_\nu(t)\sigma^z_\nu$ with Gaussian white noise
$\overline{\xi_\nu(t)\xi_\mu(t')}=2\Gamma_\phi\,\delta_{\nu\mu}\delta(t-t')$, whose
noise average is exactly Eq.~\eqref{eq:Ldeph}. In It\^o form,
\begin{equation}
  \begin{aligned}
  d\sigma^x_\nu&=-\Gamma_\phi\sigma^x_\nu\,dt-\sqrt{2\Gamma_\phi}\,\sigma^y_\nu\,dW_\nu,\\
  d\sigma^y_\nu&=-\Gamma_\phi\sigma^y_\nu\,dt+\sqrt{2\Gamma_\phi}\,\sigma^x_\nu\,dW_\nu,
  \qquad d\sigma^z_\nu=0,
  \end{aligned}
  \label{eq:deph-ito}
\end{equation}
in agreement with Ref.~\cite{Huber2022}; the drift is the It\^o correction of a
pure Stratonovich rotation. On the cluster level,
$\mathsf a_\phi=\mathsf d_\phi=\Gamma_\phi(\mathsf K^z)^2$ and
$\mathsf b_\phi=\sqrt{2\Gamma_\phi}\,\mathsf K^z$. Because $\mathsf K^z$ is
antisymmetric, $|\bm x_C|^2$ is conserved on every trajectory.

\paragraph{Collective dephasing.} 
Collective dephasing follows from $H_{\rm fluc}(t)=\xi(t)S^z$ with a single noise
$\overline{\xi(t)\xi(t')}=2\Gamma^{C}_\phi\delta(t-t')$ shared by all spins. With
$\mathsf K^z_C=\sum_{\nu\in C}\mathsf K^z_\nu$, every cluster obeys
\begin{equation}
  \begin{aligned}
  d\bm x_C={}&\Bigl[\mathsf G_C+\Gamma_\phi^{C}\bigl(\mathsf K^z_C\bigr)^2\Bigr]\bm x_C\,dt\\
  &+\sqrt{2\Gamma_\phi^{C}}\,\mathsf K^z_C\,\bm x_C\,dW ,
  \end{aligned}
  \label{eq:collective-ito}
\end{equation}
with the same increment $dW$ for all clusters. The drift contains the
intracluster cross terms $2\Gamma_\phi^{C}\mathsf K^z_\nu\mathsf K^z_\mu$, so collective
dephasing is exact inside every cluster. The terms that couple different clusters
are generated by the shared increment, and for clusters without mean-field
coupling the averaged products $\langle\bm x_C\otimes\bm x_{C'}\rangle$ follow the
exact joint Lindblad dynamics (App.~\ref{app:sde}).

\paragraph{Spontaneous decay.}
Decay has no random-unitary unravelling. We use the It\^o equations
\begin{equation}
  \begin{aligned}
  ds^x_\nu&=-\tfrac{\Gamma}{2}s^x_\nu\,dt-\sqrt{\Gamma}\,s^y_\nu\,dW^{\perp}_\nu,\\
  ds^y_\nu&=-\tfrac{\Gamma}{2}s^y_\nu\,dt+\sqrt{\Gamma}\,s^x_\nu\,dW^{\perp}_\nu,\\
  ds^z_\nu&=-\Gamma\,(s^z_\nu+1)\,dt+\sqrt{\Gamma}\,(s^z_\nu+1)\,dW^{z}_\nu,
  \end{aligned}
  \label{eq:decay-ito}
\end{equation}
with $\langle dW^\perp_\nu dW^z_\nu\rangle=c\,dt$, i.e.,
$\mathsf a_\downarrow=\mathsf d_\downarrow$,
$\mathsf b^\perp=\sqrt\Gamma\,\mathsf K^z$, and
$\mathsf b^z=\sqrt\Gamma\,\bm e_z(\bm e_0+\bm e_z)^{\mathsf T}$. The transverse
equations are those of Ref.~\cite{Huber2022}; the longitudinal amplitude, linear
in $s^z+1$, is that of the improved noise process in Appendix~C of
Ref.~\cite{Huber2022}, whose transverse noise differs from ours
(App.~\ref{app:sde}).

For any single-spin state, $\sigma^a\sigma^b+\sigma^b\sigma^a=2\delta_{ab}$, so an
exact phase-space representation requires $\langle s^a_\nu s^b_\nu\rangle=\delta_{ab}$;
the discrete initial sampling satisfies this. The single-spin dynamics has the
following properties, derived in App.~\ref{app:sde}.
\begin{enumerate}
  \item \emph{Mean values} follow the exact Bloch equations, for any drive. All
        single-spin expectation values of an isolated spin are therefore exact; the
        second moments below enter only through the mean-field coupling between
        clusters, where they set the effective interaction strength.
  \item \emph{Decay alone.} The transverse part is a random rotation about $z$, so
        $(s^x)^2+(s^y)^2$ is conserved on every trajectory, consistent with
        $T_2=2T_1$. The longitudinal noise makes $s^z+1$ log-normally distributed
        with $\langle(s^z)^2\rangle=1$, the exact result, for all times. Together,
        \begin{equation}
          \langle d\bm s_\nu^{\,2}\rangle=\Gamma\bigl(1-\langle (s^z_\nu)^2\rangle\bigr)\,dt
          \label{eq:length}
        \end{equation}
        [the condition stated in Eq.~(25) of Ref.~\cite{Huber2022}] gives
        $\langle\bm s_\nu^{\,2}\rangle=3$ for all times.
  \item \emph{Same-spin correlations.} Since distinct Pauli matrices anticommute,
        exactness requires $\langle s^{x,y}s^z\rangle=0$. The drift of
        Eq.~\eqref{eq:decay-ito} violates this whenever the spin carries a
        transverse polarization,
        $d\langle s^x s^z\rangle/dt=-\Gamma\bigl(\tfrac32\langle s^xs^z\rangle+\langle s^x\rangle\bigr)$.
        A common increment, $c=1$ as in the main text of Ref.~\cite{Huber2022}, adds
        a further noise-induced contribution. We use independent increments, $c=0$,
        which remove this contribution and leave properties 1 and 2 unchanged; the
        drift-induced part remains an artifact of the phenomenological decay noise.
  \item \emph{Coherent driving} rotates the spurious $\langle s^y s^z\rangle$ into the
        diagonal moments, so $\langle s^as^b\rangle=\delta_{ab}$ is violated already
        for a single spin. For a resonant drive $H=\frac\Omega2\sigma^x$, the
        steady state has $\langle(s^x)^2\rangle=\langle(s^y)^2\rangle
        =1+2\Gamma^2/(\Gamma^2+2\Omega^2)$, i.e., the classical spins are too long
        by up to a factor $7/3$ for weak drive, and correct only for
        $\Omega\gg\Gamma$. Intracluster coupling likewise breaks these relations;
        the cluster-level balance is Eq.~\eqref{eq:clusterlength}.
\end{enumerate}
Incoherent pumping follows from $s^z+1\to s^z-1$, with
$\mathsf a_\uparrow=\mathsf d_\uparrow$ and
$\mathsf b^z_\uparrow=\sqrt{\gamma_\uparrow}\,\bm e_z(\bm e_z-\bm e_0)^{\mathsf T}$,
and has the same properties.

\paragraph{Cluster equations and length.}
Inserting the lifted matrices into Eq.~\eqref{eq:sde-general} gives the stochastic
\dctwa{} equations for clusters of arbitrary size, with one transverse and one
longitudinal increment per spin and no further noise channels; the explicit
equations for a pair are given in App.~\ref{app:sde}. The coherent part and
dephasing conserve $|\bm x_C|^2$. For decay, each spin acts independently on every
slice of strings that agree on all sites except $\nu$, which yields
\begin{equation}
  \bigl\langle d|\bm x_C|^2\bigr\rangle=\Gamma\sum_{\nu\in C}\sum_{\bar\mu}
  \Bigl\langle x_{0_\nu\bar\mu}^2-x_{z_\nu\bar\mu}^2\Bigr\rangle\,dt ,
  \label{eq:clusterlength}
\end{equation}
where $0_\nu\bar\mu$ ($z_\nu\bar\mu$) denotes the string with $\sigma^0$
($\sigma^z$) on site $\nu$ and $\bar\mu$ on the other spins. The right-hand side
vanishes for a discrete product phase point and, for decay without intracluster
coupling or drive, for all times. Coherent intracluster dynamics creates
non-product cluster vectors, for which $\langle|\bm x_C|^2\rangle$ is conserved
only approximately. 

\paragraph{Numerical integration.}
The noise is multiplicative, so deterministic Runge--Kutta schemes with inserted
Wiener increments are inconsistent. We integrate the equivalent Stratonovich form
by Strang splitting: the Stratonovich drift is integrated with RK4, and the linear
noise flow is applied exactly (App.~\ref{app:sde}). The method keeps $x_0\equiv1$
on every trajectory. Because of the multiplicative longitudinal noise, individual
trajectories can leave the range $|s^z|\le\sqrt3$ of the discrete phase points,
and all cluster runs use the length safeguard of Sec.~\ref{sec:dctwa-jump}.

\subsection{Quantum-jump unravelling}
\label{sec:dctwa-jump}

The second route treats every cluster phase-point operator $X_C$ as an
(unnormalized) state of the wave-function Monte Carlo
method~\cite{Dalibard1992,Dum1992,Molmer1993,Plenio1998}. A trajectory is the
product $\bigotimes_C X_C$. The Lindblad generator is split into the no-jump part
$\mathcal L_0X=-i(H_{\rm eff}X-XH_{\rm eff}^\dagger)$, with
$H_{\rm eff}=H-\frac i2\sum_k\gamma_kL_k^\dagger L_k$, and the jump part
$\mathcal J_kX=\gamma_kL_kXL_k^\dagger$. For decay and dephasing of a single spin,
the no-jump matrices $\mathsf n$ and jump matrices $\mathsf j=\mathsf d-\mathsf n$ are
\begin{equation}
  \begin{aligned}
  \mathsf n_\downarrow&=-\frac\Gamma2
  \begin{pmatrix}1&0&0&1\\0&1&0&0\\0&0&1&0\\1&0&0&1\end{pmatrix},\quad
  \mathsf j_\downarrow=\frac\Gamma2
  \begin{pmatrix}1&0&0&1\\0&0&0&0\\0&0&0&0\\-1&0&0&-1\end{pmatrix},\\
  \mathsf n_\phi&=-\frac{\Gamma_\phi}{2}\mathbb 1_4,\qquad
  \mathsf j_\phi=\frac{\Gamma_\phi}{2}{\rm diag}(1,-1,-1,1),
  \end{aligned}
  \label{eq:nj}
\end{equation}
and analogously for pumping (App.~\ref{app:jump}). By the lifting lemma, the
no-jump evolution of a cluster is again linear,
\begin{equation}
  \dot{\bm x}_C=\mathsf M_C\bm x_C,\qquad
  \mathsf M_C=\mathsf G_C+\sum_{\nu\in C}\mathsf N_\nu ,
  \label{eq:nojump}
\end{equation}
with $\mathsf N_\nu$ the lifted $\mathsf n$. For clusters of size one,
Eq.~\eqref{eq:nojump} reproduces the equations of motion of
Ref.~\cite{Singh2022}, with $S^0\equiv x_0$.

\paragraph{Normalized variables and jump rates.}
We propagate the normalized variables $\hat{\bm x}_C=\bm x_C/x_0$, which obey
\begin{equation}
  \begin{aligned}
  \dot{\hat{\bm x}}_C&=\mathsf M_C\hat{\bm x}_C-\hat{\bm x}_C\,(\mathsf M_C\hat{\bm x}_C)_0 ,\\
  \frac{d\ln x_0^{C}}{dt}&=(\mathsf M_C\hat{\bm x}_C)_0=-\sum_{k\in C}p_k ,
  \end{aligned}
  \label{eq:normalized}
\end{equation}
where $p_k=\gamma_k\Tr(L_k^\dagger L_k\hat X_C)$ is the instantaneous rate of
channel $k$: $p_\nu^\downarrow=\frac\Gamma2(1+\hat x_{z_\nu})$,
$p_\nu^\uparrow=\frac{\gamma_\uparrow}{2}(1-\hat x_{z_\nu})$, and
$p^\phi_\nu=\frac{\Gamma_\phi}{2}$. The mean fields of Eq.~\eqref{eq:HMF} are
evaluated with the normalized variables.

\paragraph{Waiting times and channel selection.}
The survival probability of the global product state since the last jump is
$\mathcal N(t)=\prod_Cx_0^C(t)=\exp[-\int^t\sum_kp_k\,dt']$. As in the standard
waiting-time algorithm~\cite{Dalibard1992,Plenio1998,Daley2014}, a jump occurs
when the integrated hazard $\int\sum_kp_k\,dt'$ exceeds an exponentially
distributed threshold, which is equivalent to the criterion $\mathcal N<r$ of
Ref.~\cite{Singh2022}. The firing channel is chosen with probability
$\max(p_k,0)/\sum_l\max(p_l,0)$. The hazard is part of the deterministic flow, so
the evolution is integrated with RK4 and the jump time is located by root finding.

\paragraph{Post-jump cluster state.}
The essential ingredient for clusters is the identity
\begin{equation}
  \sigma^-_\nu X_C\,\sigma^+_\nu=|{\downarrow}\rangle\langle{\downarrow}|_\nu\otimes
  \langle{\uparrow}_\nu|X_C|{\uparrow}_\nu\rangle ,
  \label{eq:postjump}
\end{equation}
valid for an arbitrary operator $X_C$. After a decay jump, the cluster is a
product of spin $\nu$ in $|{\downarrow}\rangle$ and a conditional operator on the
remaining spins, with normalized components
\begin{equation}
  y_{\bar\mu}=\frac{\hat x_{0_\nu\bar\mu}+\hat x_{z_\nu\bar\mu}}{1+\hat x_{z_\nu}} ,
  \label{eq:conditional}
\end{equation}
where $\bar\mu$ labels strings on $C\setminus\{\nu\}$ (App.~\ref{app:jump}). The
affected spin is then resampled from the discrete Wigner function of
$|{\downarrow}\rangle$, $r_\nu=(1,\pm1,\pm1,-1)$, and the cluster is updated as
\begin{equation}
  \hat x'_\mu=r_\nu^{\mu_\nu}\,y_{\mu\setminus\nu} ,
  \label{eq:resample}
\end{equation}
while all other clusters are renormalized. Because $\overline{r^{x,y}_\nu}=0$, the
resampling reproduces Eq.~\eqref{eq:postjump} on average and restores the quantum
fluctuations of the reset spin. Since the post-jump state is a product, discrete
product sampling and quantum jumps combine naturally on the cluster level.
Pumping jumps follow with $\uparrow\leftrightarrow\downarrow$. A dephasing jump,
$\sigma^z_\nu X\sigma^z_\nu$, flips the sign of all components with
$\mu_\nu\in\{x,y\}$ at the constant rate $\Gamma_\phi/2$, which is exact inside every
cluster. Collective dephasing does not fit this scheme, because its jump
$S^zXS^z$ couples different clusters (App.~\ref{app:lifting}); results with
collective dephasing therefore use the diffusive unravelling. 

\paragraph{Non-positive phase points and signed weights.} 
For an isolated cluster, all steps above are linear in $X_C$. The waiting-time
rule, however, is a valid sampling of the jump records only if all $p_k\ge0$ along
the no-jump flow. Phase-point operators are not positive, and negative rates arise
generically: under a coherent drive $H=\frac\Omega2\sigma^x$, a phase point of
$|{\downarrow}\rangle$ with $s^y=-1$ has $\dot s^z(0)=-\Omega$, so that
$p^\downarrow<0$ immediately. The hazard then decreases, and the threshold rule
biases the no-jump probability (App.~\ref{app:jump}). The standard rule is
therefore exact only for dissipation without coherent rotation of the
dissipating spins, which includes the classical rate-equation limit of
Ref.~\cite{Singh2022}.

An unbiased alternative follows from the Dyson expansion of
$e^{(\mathcal L_0+\sum_k\mathcal J_k)t}$. Sample jumps at the rate
$\lambda=\sum_k|p_k|$, choose channel $k$ with probability $|p_k|/\lambda$, and
attach to the trajectory a weight $W$ that is multiplied by ${\rm sgn}(p_k)$ at
each jump and evolves as $d\ln W/dt=\lambda-\sum_kp_k$ between jumps. Then
\begin{equation}
  \mathbb E\bigl[W(t)\,\hat X(t)\bigr]=e^{\mathcal Lt}X(0)
  \label{eq:signed}
\end{equation}
for any isolated cluster, exactly as the diffusive unravelling reproduces
Eq.~\eqref{eq:exactlinear}. When all $p_k\ge0$, $W\equiv1$ and the standard
algorithm is recovered. A related subtlety, $p_k=0$ with $\mathcal J_k\hat X\neq0$,
does not bias Eq.~\eqref{eq:signed} but makes its variance diverge near zero
crossings of $p_k$; App.~\ref{app:jump} gives a proposal rate that avoids this.

\paragraph{Length safeguard.} 
With mean-field coupling between clusters, the dynamics is nonlinear and
individual trajectories can run away. All cluster runs, with either unravelling,
therefore use a safeguard: if the squared length $\sum_{\mu\neq0}\hat x_\mu^2$ of a
cluster vector exceeds $25$ times its initial value $D_C^2-1$, the components
$\mu\neq0$ are rescaled to this threshold, with $x_0$ unchanged. Like the
clipping $|S^z|\le\sqrt3$ used for single spins~\cite{Singh2022}, this step is
nonlinear and breaks the isolated-cluster exactness whenever it is triggered. It
also caps the large post-jump vectors that occur near zero crossings of $p_k$.

\paragraph{Relation between the two unravellings.}
Both schemes unravel the same GKSL generator. On an isolated cluster, both are
exact on average (the jump scheme in its signed-weight form) and differ only in
their fluctuations, which matter in \dctwa{} only through the nonlinear mean-field
coupling between clusters. The practical differences are summarized in
Table~\ref{tab:unravellings}. The diffusive scheme conserves $x_0$ and needs
neither event detection nor resampling, but it relies on a phenomenological choice
of noise for decay and pumping. The jump scheme is derived directly from the master
equation and treats dephasing, decay, and pumping on the same footing. Its noise
consists of discrete resets of the classical spins, which, as argued in
Ref.~\cite{Singh2022}, correctly captures classical fluctuations near dissipative
phase transitions. The benchmarks of Sec.~\ref{sec:benchmarks} show that the two
schemes are complementary: the diffusive scheme is more accurate for weakly coupled
clusters, whereas the jump scheme is more robust when the coupling between
clusters is strong.

\begin{table*}[t]
\caption{Comparison of the two \dctwa{} unravellings. Both are exact on average for
an isolated cluster (the jump unravelling with signed weights); approximations
enter only through the mean-field coupling between clusters.}
\label{tab:unravellings}
\begin{ruledtabular}
\begin{tabular}{lcc}
 & diffusive (Sec.~\ref{sec:dctwa-sde}) & quantum jump (Sec.~\ref{sec:dctwa-jump})\\
\hline
dissipative drift & $\mathsf D_\nu$ (full adjoint dissipator) & $\mathsf N_\nu$ (no-jump part)\\
fluctuations & multiplicative Wiener noise & jumps + discrete resampling\\
norm $x_0$ & conserved & decays between jumps\\
local dephasing & exact (random unitary) & exact (random sign flips)\\
collective dephasing & exact (shared random unitary) & not implemented\\
decay / pumping noise & phenomenological~\cite{Huber2022} & derived from master equation\\
mean squared length & \parbox[t]{5.2cm}{\centering exact for decay alone;\\
  approximate with drive or intracluster coupling, Eq.~\eqref{eq:clusterlength}}
  & reset at each jump\\
exactness, isolated cluster & yes & \parbox[t]{5.2cm}{\centering signed weights: yes;\\
  standard rule: only if all $p_k\ge0$}\\
integrator & It\^{o}/Stratonovich SDE scheme & RK4 + jump-time root finding\\
\end{tabular}
\end{ruledtabular}
\end{table*}


\providecommand{\dctwa}{DCTWA}

\section{Benchmarks and applications}
\label{sec:benchmarks}

We now test \dctwa{} against exact solutions of the Lindblad equation. The benchmarks
are arranged so that each isolates one source of error.
\begin{itemize}
  \item The \emph{isolated pair} (Sec.~\ref{sec:bench-pair}) contains no coupling
        between clusters. \dctwa{} must therefore be exact, and the comparison tests
        the lifting lemma and both unravellings and the convergence behavior wrt trajectories.
  \item \emph{Weakly coupled pairs} (Sec.~\ref{sec:bench-pairs}) add a tunable
        coupling between clusters, which is the only source of error of \dctwa.
        We also compare clusters that respect the strong bond with clusters that
        cut it.
  \item The \emph{dimerized chain} (Sec.~\ref{sec:bench-dimer}) extends this to an
        extended system, in which the dimerization interpolates between isolated
        pairs and a uniform chain.
  \item Finally, \emph{disordered long-range chains} (Sec.~\ref{sec:bench-disorder})
        test the method in the setting that motivates it.
\end{itemize}

\paragraph{Models and observables.}
All benchmarks are XXZ models,
$H=\sum_{\nu<\mu}J_{\nu\mu}\bigl(\sigma^x_\nu\sigma^x_\mu+\sigma^y_\nu\sigma^y_\mu
+\Delta\,\sigma^z_\nu\sigma^z_\mu\bigr)$, with either local decay (rate $\gamma$) or
local dephasing ($\Gamma_\phi=\gamma$). The initial state is the N\'eel state
$|{\uparrow\downarrow\uparrow\downarrow\cdots}\rangle$. In this state, each strongly
coupled pair starts in $|{\uparrow\downarrow}\rangle$ and performs coherent flip-flop
oscillations, which is precisely the dynamics single-spin methods cannot describe.
We monitor the staggered magnetization
$M_{\rm st}(t)=N^{-1}\sum_\nu(-1)^\nu\langle\sigma^z_\nu(t)\rangle$ and the
nearest-neighbor correlators $\langle\sigma^z_\nu\sigma^z_{\nu+1}\rangle$. As a
single figure of merit we use the root-mean-square deviation from the exact result
over the time window shown, $\epsilon=\bigl[\overline{(M_{\rm st}-M^{\rm exact}_{\rm st})^2}\bigr]^{1/2}$.

\paragraph{Methods compared.}
We denote each method by its clustering and its unravelling.
\begin{itemize}
  \item \emph{Clusterings:} single spins, which reproduce the existing open-system
        DTWA methods; pairs chosen by RG pairing (Sec.~\ref{sec:ctwa-clusters});
        and naive pairs that cut the strongest bond.
  \item \emph{Unravellings:} quantum jumps with the waiting-time rule
        (Sec.~\ref{sec:dctwa-jump}), which for single spins is the method of
        Ref.~\cite{Singh2022}; quantum jumps with signed weights; and the diffusive
        unravelling (Sec.~\ref{sec:dctwa-sde}). For single spins, the diffusive
        unravelling with a shared noise increment corresponds to
        Ref.~\cite{Huber2022}. We also show it with independent transverse and
        longitudinal increments.
\end{itemize}
We restrict the benchmarks to pairs. The formalism applies to clusters of any
size, but in the closed system, RG pairs were already nearly exact for strong
disorder, while larger clusters helped mainly in the clean
limit~\cite{Adrian2024}. Since strongly disordered systems are the main
application of \dctwa{}, and the RG scheme does not define a unique way to merge
pairs, we leave larger clusters to future work.

\paragraph{Numerical details.}
\begin{itemize}
  \item \emph{Exact reference:} the density-matrix equation is integrated with a
        fourth-order Runge--Kutta (RK4) scheme with step $0.005/J$.
  \item \emph{Jump unravelling:} the deterministic flow between jumps is integrated
        with RK4 on the output grid ($\delta t=0.02/J$). Jump times are located by
        bisection.
  \item \emph{Diffusive unravelling:} Strang splitting with step $0.005/J$. The
        Stratonovich drift is integrated with RK4, and the noise flow is applied
        exactly.
  \item \emph{Statistics:} each method uses $8$ batches of $5000$ trajectories, and
        the error bands show the standard error between batches.
  \item \emph{Safeguards:} single-spin runs use the clipping of
        Ref.~\cite{Singh2022}; cluster runs use the length guard of
        Sec.~\ref{sec:dctwa-jump}.
\end{itemize}

\begin{figure}[t]
  \includegraphics[width=\columnwidth]{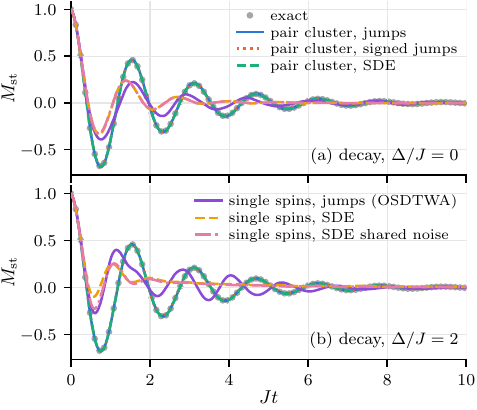}
  \caption{Isolated XXZ pair with local decay, $\gamma/J=0.5$, N\'eel start:
  staggered magnetization for (a) $\Delta=0$ and (b) $\Delta=2$. Circles: exact
  Lindblad dynamics. All three \dctwa{} variants with the pair as one cluster
  (jumps, signed jumps, diffusive) lie on top of the exact result. The single-spin
  methods (open-system DTWA with jumps, and the diffusive DTWA with independent or
  shared noise) underestimate the exchange amplitude and, for $\Delta=2$, also
  miss its frequency. Dephasing gives the same picture
  (Fig.~\ref{fig:bench01-rms}).}
  \label{fig:bench01}
\end{figure}

\begin{figure}[t]
  \includegraphics[width=\columnwidth]{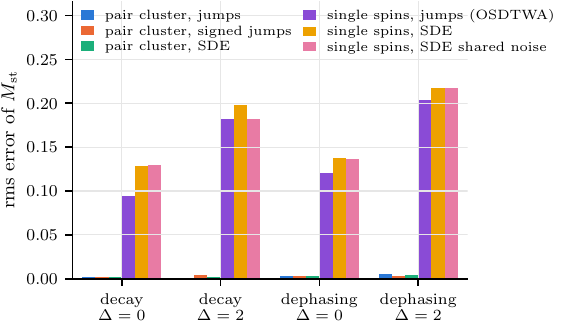}
  \caption{Root-mean-square error $\epsilon$ of the staggered magnetization for
  the isolated pair of Fig.~\ref{fig:bench01}. Pair-cluster results are at the
  level of the statistical noise, while the single-spin errors are of order
  $0.1$--$0.2$.}
  \label{fig:bench01-rms}
\end{figure}

\subsection{Isolated pair}
\label{sec:bench-pair}

We first consider a single pair with coupling $J$ and decay or dephasing at rate
$\gamma=0.5J$ (Figs.~\ref{fig:bench01} and~\ref{fig:bench01-rms}). The exact
dynamics consists of damped exchange oscillations
$|{\uparrow\downarrow}\rangle\leftrightarrow|{\downarrow\uparrow}\rangle$. In a
closed system, these oscillate at frequency $4J$ independently of $\Delta$, because
$|{\uparrow\downarrow}\rangle$ and $|{\downarrow\uparrow}\rangle$ have the same
Ising energy. With the pair as a single cluster, all three \dctwa{} variants
reproduce the exact curves within statistical errors, for both channels and both
anisotropies. Their errors are $\epsilon\lesssim0.005$, compared with
$\epsilon\approx0.09$--$0.22$ for the single-spin methods. 
This confirms the central structural result of Sec.~\ref{sec:dctwa}: for an isolated
cluster, both unravellings reproduce the exact Lindblad dynamics on average, for
decay as well as for dephasing. The signed weights are not needed here. The
standard waiting-time rule gives the same accuracy, so the bias discussed in
Sec.~\ref{sec:dctwa-jump} is small for this initial state.

The single-spin methods fail in a way that mirrors the closed-system
case~\cite{Adrian2024}. For $\Delta=0$, the exchange is mimicked by independent
precession in the mean field of the partner. This reproduces the frequency
approximately, but the amplitude is roughly halved. For $\Delta=2$, the Ising term
acts as a $z$ field on each spin and shifts the precession frequency, although in
the exact dynamics it cancels between $|{\uparrow\downarrow}\rangle$ and
$|{\downarrow\uparrow}\rangle$. The single-spin results therefore oscillate with the
wrong frequency.

The two single-spin unravellings fail differently. The jump unravelling retains
oscillations, with the wrong amplitude or frequency. The diffusive unravelling
damps them out within the first period, because its noise acts on every trajectory
at all times. Whether the noise increments are shared or independent makes no visible
difference for this observable. Dephasing gives the same picture as decay. For
$\Delta=2$, the single-spin jump unravelling in addition fails to relax to
$M_{\rm st}=0$ within the time window. Dissipation therefore does not remove the
failure of single-spin methods for strongly coupled spins. Only a cluster
description captures it.

\begin{figure}[t]
  \includegraphics[width=\columnwidth]{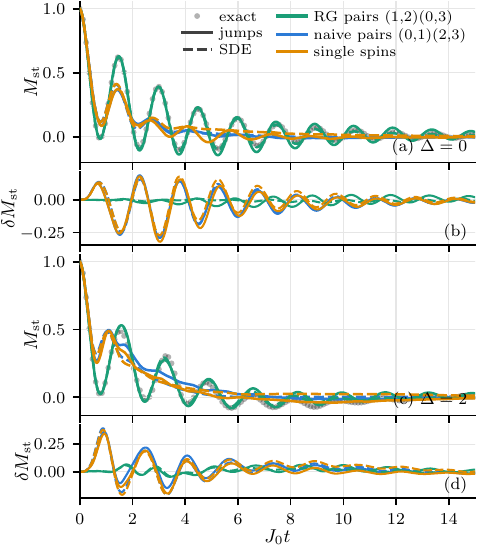}
  \caption{Weakly coupled pairs: four spins at positions $0,3,4,7$ with
  $J_{\nu\mu}=J_0|r_\nu-r_\mu|^{-3/2}$, local decay $\gamma=0.2J_0$, N\'eel start,
  and $\kappa=1$. (a,c) Staggered magnetization for $\Delta=0$ and $\Delta=2$;
  circles: exact Lindblad dynamics. (b,d) Deviation
  $\delta M_{\rm st}=M_{\rm st}-M_{\rm st}^{\rm exact}$. Color: clustering; solid:
  jumps; dashed: diffusive unravelling. RG pairs $(1,2)(0,3)$ follow the exact
  dynamics, whereas naive pairs $(0,1)(2,3)$, which cut the strongest bond, are no
  better than single spins.}
  \label{fig:bench02}
\end{figure}

\begin{figure}[t]
  \includegraphics[width=\columnwidth]{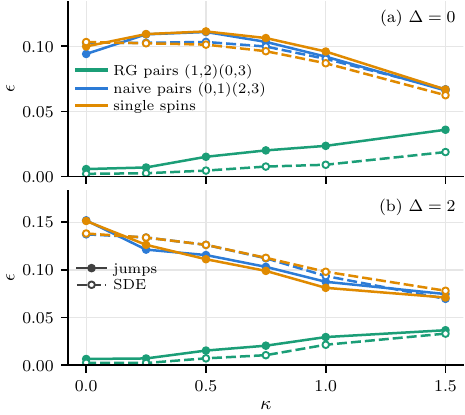}
  \caption{Error $\epsilon$ of the staggered magnetization for the geometry of
  Fig.~\ref{fig:bench02} when all couplings except the strong bond $(1,2)$ are
  scaled by $\kappa$, for (a) $\Delta=0$ and (b) $\Delta=2$. Filled symbols: jumps;
  open symbols: diffusive unravelling. At $\kappa=0$, the system is an isolated pair
  plus two free spins. RG clusters are then exact, and their error grows smoothly
  with the coupling between clusters. Single spins and naive pairs remain at
  $\epsilon\approx0.07$--$0.15$ for all $\kappa$.}
  \label{fig:bench02-kappa}
\end{figure}

\subsection{Weakly coupled pairs}
\label{sec:bench-pairs}

Next, we couple the pair to two further spins
(Figs.~\ref{fig:bench02} and~\ref{fig:bench02-kappa}). The spins sit at positions
$r=0,3,4,7$ and interact through power-law couplings $J_{\nu\mu}=J_0|r_\nu-r_\mu|^{-3/2}$.
The strongest bond is $J_{12}=J_0$. Spins $0$ and $3$ couple to the central pair
with $J_{01}=J_{23}\approx0.19J_0$ and $J_{02}=J_{13}\approx0.13J_0$, but only weakly
to each other, $J_{03}\approx0.05J_0$. RG pairing selects the clusters $(1,2)$ and
$(0,3)$, while the naive clustering of consecutive spins, $(0,1)$ and $(2,3)$, cuts the
strong bond.

The cluster choice is decisive (Fig.~\ref{fig:bench02}). With RG clusters, \dctwa{}
reproduces the exact exchange oscillations of the central pair, together with their
damping and the slow modulation by the outer spins. The errors are
$\epsilon\approx0.01$--$0.03$. 
Naive pairs give $\epsilon\approx0.09$, the same as single spins. A cluster that cuts
the dominant bond is thus of no benefit, exactly as in the closed
system~\cite{Adrian2024}.

\begin{figure*}[t]
  \includegraphics[width=\textwidth]{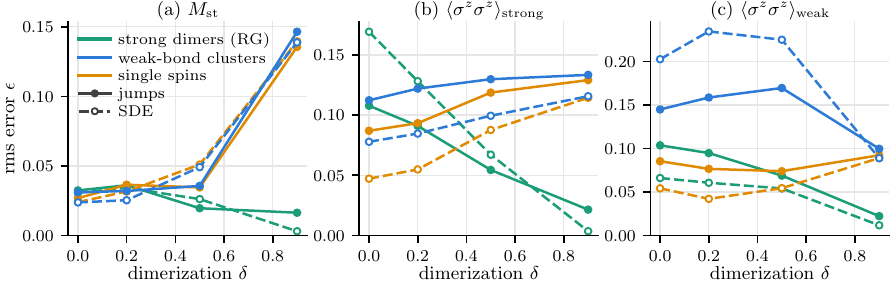}
  \caption{Dimerized XX chain, $N=8$, $\gamma=0.5J$, N\'eel start. Error $\epsilon$
  as a function of the dimerization $\delta$ for (a) the staggered magnetization and
  for $\langle\sigma^z\sigma^z\rangle$ averaged over (b) strong and (c) weak bonds.
  Color: clustering; solid lines and filled symbols: jump unravelling; dashed lines
  and open symbols: diffusive unravelling.}
  \label{fig:bench03}
\end{figure*}

\begin{figure*}[t]
  \includegraphics[width=\textwidth]{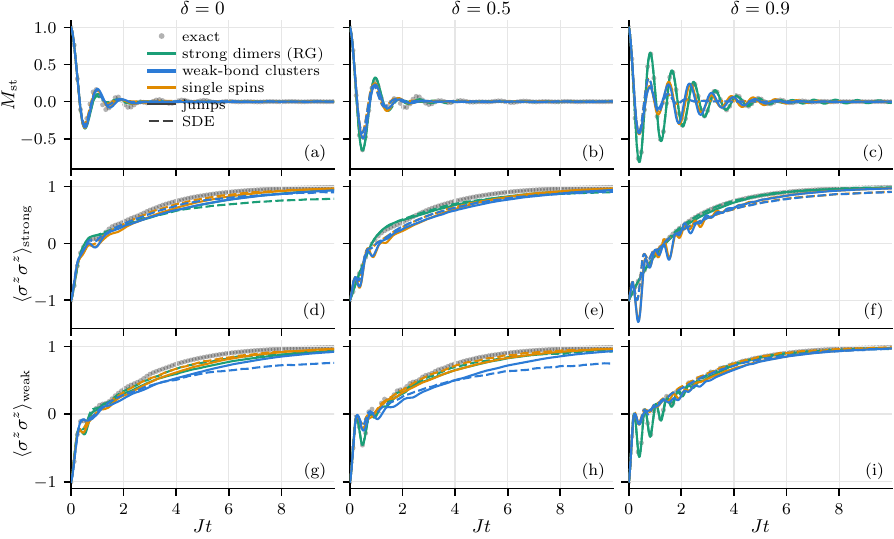}
  \caption{Time traces underlying Fig.~\ref{fig:bench03} for
  $\delta=0,\,0.5,\,0.9$ (columns). Rows: (a--c) staggered magnetization,
  (d--f) strong-bond and (g--i) weak-bond $\langle\sigma^z\sigma^z\rangle$. Circles:
  exact Lindblad dynamics; line styles as in Fig.~\ref{fig:bench03}.}
  \label{fig:bench03-traces}
\end{figure*}

The remaining error of the RG clusters comes from the mean-field coupling between
clusters. It is concentrated at late times. In the jump unravelling, the exchange
oscillations of the central pair persist with an amplitude of a few percent beyond
$J_0t\approx7$, where the exact dynamics has already dephased. In the exact
dynamics, the dephasing is caused by correlations between the central pair and the
outer spins. These correlations are only approximated by the trajectory-to-trajectory
fluctuations of the mean field.

To quantify the error caused by the coupling between clusters, we scale all couplings
except $J_{12}$ by a factor $\kappa$ (Fig.~\ref{fig:bench02-kappa}). At $\kappa=0$,
the system decomposes into an isolated pair and two free spins. RG clusters are then
exact, with $\epsilon$ at the noise level, whereas single spins and naive pairs show
the isolated-pair error of Sec.~\ref{sec:bench-pair}. As $\kappa$ increases, the
RG error grows smoothly. It remains below $0.04$ up to $\kappa=1.5$, where the
largest coupling between clusters is about $0.29J_0$. 
The single-spin and naive errors, in contrast, decrease with $\kappa$ but remain three
to ten times larger. This decrease is expected: as the couplings to the outer spins
grow, the central pair is increasingly dephased by its environment, and the
coherent exchange that single-spin methods miss carries less weight.

In this benchmark, the diffusive unravelling gives smaller errors than the jump
unravelling for the RG clusters. At $\kappa=1$, the errors are $\epsilon\approx0.009$
versus $0.023$ for $\Delta=0$, and $0.022$ versus $0.030$ for $\Delta=2$. 
The two unravellings agree for the isolated pair, so this difference must arise from
their different fluctuations, which enter only through the mean-field coupling between
clusters. As the dimerized chain shows (Sec.~\ref{sec:bench-dimer}), this advantage is
limited to weak coupling between clusters. When that coupling is comparable to the
coupling within a cluster, the diffusive unravelling develops a systematic bias in
intra-cluster correlators, and the jump unravelling becomes the more reliable choice.

\subsection{Dimerized XX and XXZ chains}
\label{sec:bench-dimer}

We consider the dimerized chain
\begin{equation}
  H=J\sum_{\nu=1}^{N-1}\bigl[1-(-1)^\nu\delta\bigr]
    \bigl(\sigma^x_\nu\sigma^x_{\nu+1}+\sigma^y_\nu\sigma^y_{\nu+1}
          +\Delta\,\sigma^z_\nu\sigma^z_{\nu+1}\bigr)
  \label{eq:dimer}
\end{equation}
with open boundaries, $N=8$, $\Delta=0$, and local decay $\gamma=0.5J$
(Figs.~\ref{fig:bench03} and~\ref{fig:bench03-traces}). The bonds $(1,2),(3,4),\dots$
have strength $J(1+\delta)$, and the bonds in between have $J(1-\delta)$. The
dimerization $\delta$ thus tunes the ratio of the inter-dimer to the intra-dimer
coupling, $(1-\delta)/(1+\delta)$. It interpolates between $N/2$ isolated pairs
($\delta=1$) and the uniform chain ($\delta=0$), where no pairing is preferred. We
compare three clusterings:
\begin{itemize}
  \item single spins;
  \item strong dimers $(1,2),(3,4),\dots$, which is the RG choice;
  \item weak-bond clusters $(1),(2,3),\dots,(N)$, which cut every strong bond.
\end{itemize}
Besides $M_{\rm st}$, we monitor $\langle\sigma^z\sigma^z\rangle$ averaged over strong
and over weak bonds. Each clustering treats one bond type inside its clusters and the
other at the mean-field level, which shows where its error originates. The results
use $1000$ trajectories per batch. 

\paragraph{Strong dimerization.}
For $\delta=0.9$, the strong-dimer clusters reproduce the exact dynamics, with
$\epsilon(M_{\rm st})\approx0.003$ for the diffusive and $0.016$ for the jump
unravelling. 
Single spins and weak-bond clusters both fail, with $\epsilon\approx0.14$, and they
fail in the same way as for the isolated pair. Their exchange oscillations on the
strong bonds have about half the amplitude, which is also visible in the strong-bond
correlator ($\epsilon\approx0.11$--$0.13$). The weak-bond clusters gain nothing from
treating the weak bonds exactly, because those bonds hardly matter at this
dimerization.

\paragraph{Crossover.}
At $\delta=0.5$, the strong-dimer clusters remain the most accurate, with
$\epsilon(M_{\rm st})\approx0.02$ against $0.035$--$0.05$ for the other clusterings.
For $\delta\lesssim0.2$, all methods give $\epsilon(M_{\rm st})\approx0.03$. 
This is expected: the uniform chain offers no preferred pairing, and every clustering
into pairs cuts half of the equally strong bonds. All methods miss the small,
long-lived oscillations of $M_{\rm st}$ in the uniform chain
(Fig.~\ref{fig:bench03-traces}). These reflect coherent dynamics along the entire chain,
which clusters of two spins cannot capture. The advantage of pair clusters therefore
sets in once the inter-dimer coupling falls below roughly one third of the intra-dimer
coupling, $\delta\gtrsim0.5$.

\paragraph{Limitation of the diffusive unravelling.}
The bond-resolved correlators reveal a qualitative difference between the two
unravellings. For small $\delta$, the diffusive unravelling with clusters relaxes the
\emph{intra-cluster} correlator to a wrong steady-state value. With strong-dimer
clusters, the strong-bond $\langle\sigma^z\sigma^z\rangle$ saturates near $0.8$
instead of approaching $1$, the value of the fully decayed state, and $\epsilon$
reaches $0.17$ at $\delta=0$. With weak-bond clusters, the same happens to the
weak-bond correlator ($\epsilon\approx0.2$). The jump unravelling with the same
clusters, and both unravellings with single spins, do not show this effect. The
bias vanishes with increasing $\delta$, and it is absent for the isolated and the
weakly coupled pairs.

We have checked that the bias is a property of the method and not a numerical
artefact. It is reproduced by two independent implementations (Python and Julia), it
does not change when the step of the stochastic integration is halved, and it is
insensitive to the safeguard against diverging trajectories. It is larger for
stronger dissipation: at $\gamma=0.1J$, the diffusive and jump unravellings give
comparable errors for the strong-bond correlator ($\epsilon\approx0.080$ and $0.085$),
whereas at $\gamma=0.5J$ they differ by a factor of $1.6$.
The bias thus arises when the multiplicative decay noise, whose amplitude grows as
$\sqrt\gamma$, acts together with a strong mean-field coupling between clusters.
In this situation, the noise drives the independent intra-cluster correlators away
from their exact values, whereas the jump unravelling repeatedly resets the
trajectories to physical post-jump states. A precise characterization of this effect
is left for future work.


\begin{figure*}[t]
  \includegraphics[width=\columnwidth]{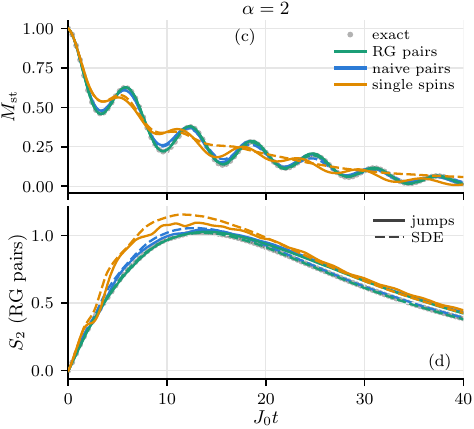}\hfill
  \includegraphics[width=\columnwidth]{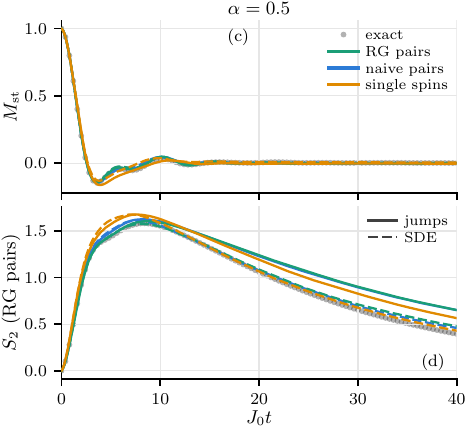}
  \caption{Disordered long-range XX chain, $N=8$, $f=0.1$, $\gamma=0.05J_0$, N\'eel
  start, averaged over $20$ realizations, for $\alpha=2$ (a,b) and $\alpha=0.5$ (c,d).
  (a,c) Staggered magnetization; (b,d) R\'enyi-2 entropy of the RG pairs,
  Eq.~\eqref{eq:renyi2}, averaged over the pairs. Circles: exact Lindblad dynamics.
  Color: clustering; solid: jumps; dashed: diffusive unravelling.}
  \label{fig:bench04}
\end{figure*}

\begin{figure*}[t]
  \includegraphics[width=\columnwidth]{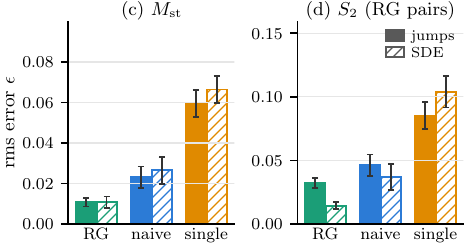}\hfill
  \includegraphics[width=\columnwidth]{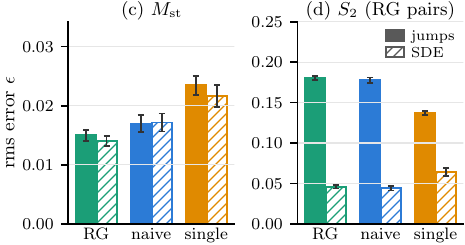}
  \caption{Disorder-averaged errors $\epsilon$ of the staggered magnetization and of
  the R\'enyi-2 entropy for the data of Fig.~\ref{fig:bench04}, for $\alpha=2$ (a,b)
  and $\alpha=0.5$ (c,d). Filled bars: jumps; hatched bars: diffusive unravelling.
  Error bars: standard error of the disorder average.}
  \label{fig:bench04-err}
\end{figure*}

\subsection{Disordered long-range chains}
\label{sec:bench-disorder}

As an application, we turn to the setting that motivates the method: spins at random
positions with long-range interactions,
\begin{equation}
  \begin{aligned}
  H&=\sum_{i<j}J_{ij}\bigl(\hat s^x_i\hat s^x_j+\hat s^y_i\hat s^y_j+\Delta\,\hat s^z_i\hat s^z_j\bigr),\\
  J_{ij}&=J_0\,|r_i-r_j|^{-\alpha},
  \end{aligned}
  \label{eq:disorder}
\end{equation}
with $\hat{\bm s}_i=\frac12\hat{\bm\sigma}_i$, open boundaries, and local decay at
rate $\gamma$ on every spin. The $N$ spins occupy random distinct sites $r_i$ of a
lattice of length $L$ with unit spacing, at density $f=N/L$. In the closed system,
this model has been studied with $\Delta=0$ for the entanglement of ground and excited
states and for its growth after a
quench~\cite{javad2020,javad2022,javad2023}. Analytical predictions based on the
real-space renormalization group agree well with exact results at low density
($f=10\%$) and for $\alpha\gtrsim1.8$, and cTWA with RG clusters reproduces the
closed-system dynamics accurately in this regime~\cite{Adrian2024}. Here, low density
means strong disorder: couplings within the RG pairs exceed the couplings between
pairs by orders of magnitude. According to Secs.~\ref{sec:bench-pairs}
and~\ref{sec:bench-dimer}, this is the regime in which \dctwa{} with RG clusters
should be most accurate.

Starting from the N\'eel state, we monitor $M_{\rm st}(t)$ and the R\'enyi-2 entropy
of the RG pairs. Expanding the two-site reduced density matrix in Pauli strings,
$\hat\rho_{ij}=\frac14\sum_{\alpha\beta}\langle\hat\sigma^\alpha_i\hat\sigma^\beta_j\rangle
\hat\sigma^\alpha_i\hat\sigma^\beta_j$, gives
\begin{equation}
  S_2(\hat\rho_{ij})=-\log_2\Tr\hat\rho_{ij}^2
  =2-\log_2\sum_{\alpha\beta}\langle\hat\sigma^\alpha_i\hat\sigma^\beta_j\rangle^2 ,
  \label{eq:renyi2}
\end{equation}
with $\alpha,\beta\in\{0,x,y,z\}$. For an RG pair, all sixteen correlators are
variables of a single cluster, so \dctwa{} with RG clusters evaluates
Eq.~\eqref{eq:renyi2} without any factorization. In single-spin and naive
clusterings, the correlators across a cut bond factorize. In an open system,
$S_2$ measures the total mixedness of the pair. It therefore contains, besides the
entanglement with the rest of the chain, the mixing caused by the environment. In the
presence of decay, $S_2$ first grows and then returns to zero as the system relaxes
to the pure, fully polarized state.

We average over $R=20$ disorder realizations with $N=8$ spins at density $f=0.1$,
$\Delta=0$, and weak decay $\gamma=0.05J_0$, and we compare two interaction exponents.
For $\alpha=2$, the RG description is known to be accurate in the closed
system~\cite{javad2020,Adrian2024}. For $\alpha=0.5$, the interactions are so
long-ranged that each spin couples to all others with comparable strength. The RG
pairs then carry no particular weight. Each method uses $4$ batches of $500$
trajectories per realization, 
and the exact Lindblad dynamics of every realization serves as the reference. Error
bars give the standard error of the disorder average.

\paragraph{Strong disorder ($\alpha=2$).}
The disorder-averaged staggered magnetization shows damped oscillations, which are
dominated by the exchange dynamics within the strongest pairs
(Fig.~\ref{fig:bench04}, left). With RG clusters, \dctwa{} reproduces them over the
entire time window. The error is $\epsilon(M_{\rm st})\approx0.011$ for both
unravellings, compared with $0.060$--$0.066$ for single spins
(Fig.~\ref{fig:bench04-err}, left). 
Single spins again damp the exchange oscillations too strongly. Naive pairs of
consecutive spins lie in between, with $\epsilon\approx0.023$--$0.026$. At this density,
two consecutive spins are often, but not always, the most strongly coupled pair, so
the naive clustering coincides partly with the RG one.

The entropy of the RG pairs makes the advantage of the cluster description
particularly clear. $S_2$ rises as the pair becomes entangled with the rest of the
chain and mixed by the environment, reaches a maximum around $J_0t\approx13$, and
then decays as the system relaxes to the fully polarized state. With RG clusters and
the diffusive unravelling, \dctwa{} follows the exact curve within the line width,
with $\epsilon(S_2)\approx0.014$. The jump unravelling gives $0.032$, while single
spins overestimate the entropy maximum and reach $\epsilon(S_2)\approx0.09$--$0.10$.
This difference reflects the central point of the method. For RG clusters, all
sixteen two-site correlators entering Eq.~\eqref{eq:renyi2} are variables of a
single cluster. For single spins, they are products of single-spin variables, which
cannot represent the correlations within a strongly coupled pair.

\paragraph{Very long-range interactions ($\alpha=0.5$).}
For $\alpha=0.5$ the picture changes (Fig.~\ref{fig:bench04}, right). The staggered
magnetization relaxes within a few oscillations, and all methods describe it well,
with $\epsilon(M_{\rm st})\approx0.014$--$0.024$. 
This is consistent with the general expectation for semiclassical methods: when every
spin couples to many others with comparable strength, the mean-field decoupling
becomes accurate, and the choice of clusters matters little. The entropy, however,
reveals a clear dependence on the unravelling. At late times, the jump unravelling
overestimates $S_2$ for every clustering, with $\epsilon(S_2)\approx0.14$--$0.18$,
whereas the diffusive unravelling stays close to the exact curve, with
$\epsilon(S_2)\approx0.045$--$0.064$ (Fig.~\ref{fig:bench04-err}, right). 
Since the effect is equally present for single spins and for clusters, it is a
property of the jump unravelling rather than of the cluster decomposition. In the
jump scheme, each decay event resets one spin of a trajectory, while the remaining
spins evolve deterministically in the mean field of all others. This apparently
underestimates the rate at which pairs return to a pure state when every spin is
coupled to many others.

\paragraph{Summary of the benchmarks.}
Together with Secs.~\ref{sec:bench-pair}--\ref{sec:bench-dimer}, these results give a
consistent picture.
\begin{enumerate}
  \item Choosing clusters by RG pairing is the decisive ingredient whenever the
        dynamics is dominated by strongly coupled pairs. This is the case in isolated
        and weakly coupled pairs, in strongly dimerized chains, and in strongly
        disordered systems with $\alpha\gtrsim2$. In these regimes, \dctwa{} reduces
        the error of single-spin methods by up to an order of magnitude, for local
        observables and for pair entropies alike.
  \item For nearly uniform or very long-range couplings, no clustering into pairs is
        preferred, and all methods perform similarly for local observables.
  \item Neither unravelling is uniformly superior. The diffusive one is more accurate
        for weak dissipation or weakly coupled clusters, including the pair entropy
        in long-range systems. The jump unravelling is more robust when strong coupling
        between clusters meets substantial dissipation.
\end{enumerate}

\providecommand{\dctwa}{DCTWA}

\section{Conclusion and outlook}
\label{sec:conclusion}

We have developed the dissipative cluster truncated Wigner approximation (\dctwa), a
semiclassical method for open quantum spin systems described by a Lindblad master
equation. It treats groups of strongly coupled spins exactly and couples different
groups at the mean-field level along each trajectory. The method rests on a simple
structural property, the lifting lemma: local dissipators act on the cluster phase
space as Kronecker products of single-spin generators with identities. The exact
open-system dynamics of an isolated cluster is therefore linear and closed in the
cluster variables.

On this basis we constructed two unravellings. The diffusive unravelling generalizes
the stochastic dissipative DTWA of Ref.~\cite{Huber2022} to clusters. It treats
dephasing as an exact random unitary, and for decay alone it reproduces the
longitudinal second moment and conserves the mean squared spin length
exactly.
Ref.~\cite{Singh2022}. It exploits the fact that the state after a jump factorizes
into the jumped spin and a conditional state of the remaining cluster, and a
signed-weight variant removes the bias caused by non-positive phase-point operators,
whose rates become negative generically under coherent driving. 
Both unravellings, the jump unravelling in its signed-weight form, reproduce the
exact dynamics of an isolated cluster on average, so that all approximations are
confined to the coupling between clusters.

Benchmarks against exact Lindblad dynamics confirm this picture.
\begin{itemize}
  \item For an isolated pair, every \dctwa{} variant is exact within statistical
        errors, for both decay and dephasing. The existing single-spin methods, in
        both their jump and diffusive forms, miss the amplitude and, for anisotropic
        couplings, also the frequency of the exchange dynamics.
  \item For weakly coupled pairs and dimerized chains, clusters chosen by RG pairing
        reduce the error by more than an order of magnitude, while clusters that cut
        the strong bonds give no improvement over single spins. The advantage
        persists as long as the coupling between clusters is weaker than roughly a
        third of the coupling within them.
  \item In strongly disordered long-range chains ($\alpha=2$), RG clusters
        reproduce both the staggered magnetization and the R\'enyi-2 entropy of the
        strongly coupled pairs, where single-spin methods fail. For very long-range
        interactions ($\alpha=0.5$), all clusterings perform similarly.
  \item The two unravellings differ in their robustness. The diffusive unravelling
        is the more accurate one at weak dissipation and for weakly coupled clusters,
        including the pair entropy in long-range systems. For strong coupling between
        clusters and substantial dissipation, however, it biases the intra-cluster
        correlators, whereas the jump unravelling remains reliable.
\end{itemize}

Several directions follow naturally. The accuracy can be improved systematically
with larger clusters. Testing the convergence with cluster size in the uniform chain,
where pairs are insufficient, is the obvious next step. The most promising
applications are larger spatially disordered systems, such as randomly placed
Rydberg atoms, dipolar molecules, and spin defects in solids. In these systems,
strongly coupled pairs dominate the dynamics and the RG clustering is known to work
well for closed systems~\cite{Adrian2024}. The present formalism extends without
change to incoherent pumping, to collective dephasing in the diffusive unravelling,
and, through the jump unravelling, to other local jump operators.

The regime-dependent biases of the two unravellings, which affect intra-cluster
correlators in the diffusive scheme and pair entropies in the jump scheme, deserve a
closer analysis. For the diffusive scheme, a natural starting point is the decay
noise, which we have taken from the phenomenological construction of
Ref.~\cite{Huber2022}. Mink \emph{et al.} derived stochastic equations for decay and
pumping from an exact equation of motion for the continuous SU(2) Wigner
function~\cite{Mink2022}, and the Keldysh path-integral formulation of
Ref.~\cite{Noel2026} provides a systematic route to corrections beyond the
semiclassical limit. Whether these constructions can be lifted to the cluster phase
space, and whether they remove the biases observed here, is an open question that
could guide the construction of noise models that are accurate for strongly coupled
clusters.
\providecommand{\dctwa}{acknowledgments}

\section{Acknowledgments}
\label{sec:acknow}
This research is supported by funding from the German Research Foundation (DFG) under the project identifiers 398816777-SFB 1375 (NOA) and 550495627-FOR 5919 (MLCQS), from the Carl-Zeiss-Stiftung within the QPhoton Innovation Project MAGICQ, and from the Federal Ministry of Research, Technology and Space (BMFTR) under project BeRyQC. During the preparation of this work, we used AI-assisted tools: Claude (Anthropic) to refine the analysis and plotting code, and ChatGPT (OpenAI) for grammar checking and phrasing of the text. The authors reviewed, tested, and edited all outputs and
take full responsibility for the content of this article. The authors are grateful to Adrian Braemer for insightful comments on an earlier version of this manuscript.

\providecommand{\dctwa}{Code availability}

\section*{Code availability}
\label{sec:code}
The codes used for the numerical calculations and for reproducing the
figures in this work are publicly available at
\url{https://github.com/javahedi/project-open-ctwa}.

\appendix
\providecommand{\dctwa}{DCTWA}
\providecommand{\Tr}{\operatorname{Tr}}
\providecommand{\diss}{\mathcal{D}}

\section{Pauli transfer matrices and the single-spin matrices}
\label{app:ptm}
This appendix fixes the matrix representation used throughout Sec.~\ref{sec:dctwa}.
We define the Pauli transfer matrix of a superoperator and derive the single-spin
matrices for decay, pumping, and dephasing, as well as the rotation generator
$\mathsf K^z$.
\paragraph{From superoperators to matrices.}
For a cluster of $n_C$ spins, any operator can be expanded as
$X=D_C^{-1}\sum_\mu x_\mu P_\mu$ with $x_\mu=\Tr(P_\mu X)$. A linear
superoperator $\mathcal E$ (a commutator, a dissipator, a jump) therefore acts on the
coefficient vector as a $4^{n_C}\times4^{n_C}$ matrix,
\begin{equation}
  (\mathsf E)_{\mu\nu}=\frac1{D_C}\Tr\bigl(P_\mu\,\mathcal E(P_\nu)\bigr)
  =\frac1{D_C}\Tr\bigl(\mathcal E^\dagger(P_\mu)\,P_\nu\bigr),
  \label{eq:app-ptm}
\end{equation}
so that $\dot X=\mathcal E X$ is equivalent to $\dot{\bm x}=\mathsf E\bm x$. In
quantum information this matrix is called the Pauli transfer matrix of
$\mathcal E$. The two forms in Eq.~\eqref{eq:app-ptm} correspond to the
Schr\"odinger and the Heisenberg picture and give the same matrix. The matrix
$\mathsf G_C$ of Eq.~\eqref{eq:GH} is Eq.~\eqref{eq:app-ptm} for
$\mathcal E=-i[H^{\rm MF}_C,\,\cdot\,]$. Because the Pauli strings are orthogonal and
the commutator with a Hermitian operator is anti-Hermitian, $\mathsf G_C$ is real and
antisymmetric. Its first row vanishes, since $\Tr[H,X]=0$.

\paragraph{Decay matrix $\mathsf d_\downarrow$.}
With $\sigma^-=|{\downarrow}\rangle\langle{\uparrow}|$ and
$\sigma^+\sigma^-=\frac12(\mathbb 1+\sigma^z)$, the adjoint dissipator
$\diss^\dagger[\sigma^-](O)=\sigma^+O\sigma^--\frac12\{\sigma^+\sigma^-,O\}$
acts on the four Pauli matrices as follows:
\begin{itemize}
  \item $O=\mathbb 1$: $\sigma^+\sigma^--\sigma^+\sigma^-=0$.
  \item $O=\sigma^x$: $\sigma^+\sigma^x\sigma^-=0$ because $\sigma^\pm\sigma^\pm=0$,
        and $\frac12\{\frac12(\mathbb 1+\sigma^z),\sigma^x\}=\frac12\sigma^x$ because
        $\{\sigma^z,\sigma^x\}=0$. Hence $\diss^\dagger(\sigma^x)=-\frac12\sigma^x$.
        The same holds for $\sigma^y$.
  \item $O=\sigma^z$: $\sigma^z\sigma^-=-\sigma^-$, so
        $\sigma^+\sigma^z\sigma^-=-\frac12(\mathbb 1+\sigma^z)$, and
        $\frac12\{\frac12(\mathbb 1+\sigma^z),\sigma^z\}=\frac12(\sigma^z+\mathbb 1)$.
        Hence $\diss^\dagger(\sigma^z)=-(\mathbb 1+\sigma^z)$.
\end{itemize}
Reading off the coefficients row by row and multiplying by $\Gamma$ gives
$\mathsf d_\downarrow$ in Eq.~\eqref{eq:dmatrices}. The row of $\sigma^z$ contains a
$-1$ in the column of $\sigma^0$. This entry drives $z$ towards $-x^0$, i.e.,
towards $-1$ for a normalized state. It is the reason why the norm component $x^0$
must be kept in the vector $\bm x$, even though it is constant in the closed
system. Pumping follows from $\sigma^-\leftrightarrow\sigma^+$, which flips the sign
of that entry. Dephasing with $L=\sigma^z$ at rate $\Gamma_\phi/2$ gives
$\diss^\dagger(O)=\frac{\Gamma_\phi}2(\sigma^zO\sigma^z-O)$, which annihilates
$\mathbb 1,\sigma^z$ and maps $\sigma^{x,y}\mapsto-\Gamma_\phi\sigma^{x,y}$.

\paragraph{Rotation generator.}
From $(-i)[\sigma^z/2,\sigma^x]=\sigma^y$ and $(-i)[\sigma^z/2,\sigma^y]=-\sigma^x$,
the only non-zero entries of $\mathsf K^z$ are $(\mathsf K^z)_{yx}=1$ and
$(\mathsf K^z)_{xy}=-1$. Hence $(\mathsf K^z)^2={\rm diag}(0,-1,-1,0)$ and
$\mathsf d_\phi=\Gamma_\phi(\mathsf K^z)^2$.

\section{Lifting lemma}
\label{app:lifting}
This appendix proves the lifting lemma, Eq.~\eqref{eq:liftingkron}, illustrates it
with a two-spin correlator, and explains why it ensures closure, efficient
evaluation, and a common template for both unravellings. It also explains why an
unravelling is needed once clusters are coupled.
\paragraph{Statement.}
Let $L$ act only on spin $\nu$ of cluster $C$, and let $\mathsf d$ be the
$4\times4$ matrix of $\diss^\dagger[L]$ on that spin. Then the
$4^{n_C}\times4^{n_C}$ matrix of $\diss^\dagger[L]$ on the cluster is
$\mathsf D_\nu=\mathbb 1_4\otimes\cdots\otimes\mathsf d\otimes\cdots\otimes\mathbb 1_4$,
with $\mathsf d$ in slot $\nu$.

\paragraph{Proof.}
Write a string as $P_\mu=\sigma^{a}_\nu\otimes B$, where $a=\mu_\nu$ and $B$ is the
string on the other spins. Since $L=L_\nu\otimes\mathbb 1$,
\begin{align*}
  L^\dagger(\sigma^a\otimes B)L&=(L_\nu^\dagger\sigma^aL_\nu)\otimes B,\\
  \{L^\dagger L,\sigma^a\otimes B\}&=\{L_\nu^\dagger L_\nu,\sigma^a\}\otimes B,
\end{align*}
so that $\diss^\dagger[L](\sigma^a\otimes B)=\diss^\dagger[L_\nu](\sigma^a)\otimes B
=\sum_b\mathsf d_{ab}\,\sigma^b\otimes B$. This is Eq.~\eqref{eq:lifting}. The
string $B$ is a spectator, which in matrix form is the identity $\mathbb 1_4$ on every
other slot. $\square$

The word ``lifting'' refers to this embedding of a single-spin object into the
cluster space, in the same way that $\sigma^a_\nu$ is the single-spin matrix
$\sigma^a$ lifted to $\mathbb 1\otimes\cdots\otimes\sigma^a\otimes\cdots\otimes\mathbb 1$.
The statement is the Pauli-transfer-matrix form of the elementary fact that a
channel acting on one subsystem is $\mathcal E\otimes{\rm id}$, together with the fact
that the Pauli transfer matrix of ${\rm id}$ is the identity.

\paragraph{Worked example.}
For a pair $C=\{1,2\}$ with decay on both spins, consider the correlator
$x_{zx}=\langle\sigma^z_1\sigma^x_2\rangle$. Spin~1 contributes
$(\mathsf D_1\bm x)_{zx}=\sum_b(\mathsf d_\downarrow)_{zb}\,x_{bx}=-\Gamma(x_{0x}+x_{zx})$,
and spin~2 contributes
$(\mathsf D_2\bm x)_{zx}=(\mathsf d_\downarrow)_{xx}\,x_{zx}=-\frac\Gamma2x_{zx}$.
The sum is the drift of $dx_{zx}$ in Sec.~\ref{sec:dctwa-sde}. Each spin acts only
on its own index of the string.

\paragraph{Why it matters.}
\begin{enumerate}
  \item \emph{Closure.} A dissipator on a spin in $C$ maps strings on $C$ to strings
        on $C$. It never produces correlators between $C$ and another cluster, so
        adding local dissipation requires no new truncation. Together with
        Eq.~\eqref{eq:GH}, this gives the exact, linear equation
        \eqref{eq:exactlinear} for an isolated cluster. A jump operator that spans
        two clusters, such as collective decay $\sum_\nu\sigma^-_\nu$, does not have
        this property. Its term $\sigma^-_\nu\rho\,\sigma^+_\mu$ with $\nu\in C$ and
        $\mu\in C'$ couples the clusters and would require an additional mean-field
        decoupling.
  \item \emph{Cost.} $\mathsf D_\nu\bm x$ is evaluated by reshaping $\bm x$ into a
        tensor with $n_C$ indices of dimension four and contracting index $\nu$ with
        $\mathsf d$. This costs $4\cdot4^{n_C}$ operations per spin, compared with
        $16^{n_C}$ for a dense matrix.
  \item \emph{Template for unravellings.} Every single-spin matrix used below
        ($\mathsf a$, $\mathsf b$, $\mathsf n$, $\mathsf j$) is lifted in the same way.
        An unravelling therefore only needs to be specified for one spin.
\end{enumerate}

\paragraph{Why unravel at all?}
For an isolated cluster, Eq.~\eqref{eq:exactlinear} could be integrated directly.
With several clusters, however, the mean fields in $\mathsf G_C$ depend on the
variables of other clusters, and the equations become nonlinear. In a truncated
Wigner description, the correlations between clusters are carried by the spread
between trajectories, not by any single trajectory. A purely deterministic damped
flow shrinks every phase point and removes this spread. A simple example is
$\langle(\sigma^x)^2\rangle=1$, which holds in any state: under the deterministic
flow $\dot s^x=-\frac\Gamma2s^x$, every trajectory gives
$(s^x)^2\to e^{-\Gamma t}$, so this identity is violated. The unravellings restore the
correct fluctuations while keeping the mean exact.

\section{Diffusive unravelling}
\label{app:sde}
Here we collect the derivations for the diffusive unravelling of
Sec.~\ref{sec:dctwa-sde}: the It\^o--Stratonovich conversion used in the numerical
scheme, the equations for local and collective dephasing, the proofs of the
single-spin properties of the decay noise, the relation to the noise of
Ref.~\cite{Huber2022}, the explicit pair-cluster equations, and the cluster length
balance, Eq.~\eqref{eq:clusterlength}.
\paragraph{It\^o versus Stratonovich.}
For the linear equation $d\bm x=\mathsf A\bm x\,dt+\sum_k\mathsf B_k\bm x\,dW_k$ in It\^o
form, $\langle dW_k\rangle=0$, and the increment is independent of $\bm x(t)$. Hence
$d\langle\bm x\rangle=\mathsf A\langle\bm x\rangle dt$, and the mean is fixed by
the drift alone. The same equation in Stratonovich form has the drift
$\mathsf A^{\rm S}=\mathsf A-\frac12\sum_{kl}c_{kl}\mathsf B_k\mathsf B_l$. A pure rotation
in Stratonovich form ($\mathsf A^{\rm S}=0$, $\mathsf B$ antisymmetric) therefore
appears in It\^o form with the damping $\frac12\mathsf B^2$. In the benchmarks, the
Stratonovich drift is integrated with RK4 and the noise flow
$\exp(\sum_k\mathsf B_k\Delta W_k)$ is applied exactly, in a Strang splitting. For
decay, the transverse Stratonovich drift vanishes, and the longitudinal drift is
$-\frac32\Gamma(s^z+1)$ for any $c$ (see below).

\paragraph{Dephasing.}
Writing $\xi_\nu\,dt=\sqrt{2\Gamma_\phi}\,dW_\nu$, the stochastic Hamiltonian
$H_{\rm fluc}=\frac12\sum_\nu\xi_\nu\sigma^z_\nu$ gives the Stratonovich equations
\begin{equation}
  \begin{aligned}
  d\sigma^x_\nu&=-\sqrt{2\Gamma_\phi}\,\sigma^y_\nu\circ dW_\nu,\\
  d\sigma^y_\nu&=+\sqrt{2\Gamma_\phi}\,\sigma^x_\nu\circ dW_\nu,\qquad
  d\sigma^z_\nu=0 ,
  \end{aligned}
  \label{eq:deph-strat}
\end{equation}
which are pure rotations without drift. Conversion to It\^o form adds
$\frac12(2\Gamma_\phi)(\mathsf K^z_\nu)^2\bm x$ with
$(\mathsf K^z_\nu)^2={\rm diag}(0,-1,-1,0)$, which is Eq.~\eqref{eq:deph-ito}.
Averaging the stochastic unitary over the noise gives
$\overline{\dot\rho}=-\Gamma_\phi[\frac{\sigma^z}{2},[\frac{\sigma^z}{2},\rho]]
=\frac{\Gamma_\phi}{2}(\sigma^z\rho\sigma^z-\rho)$, i.e., Eq.~\eqref{eq:Ldeph}.
For the length, with $\mathsf A=\Gamma_\phi\mathsf K^2$ and
$\mathsf B=\sqrt{2\Gamma_\phi}\mathsf K$, It\^o's rule gives
\begin{equation*}
  \begin{aligned}
  d|\bm x|^2={}&2\Gamma_\phi\,\bm x^{\mathsf T}(\mathsf K^2+\mathsf K^{\mathsf T}\mathsf K)\bm x\,dt\\
   &+2\sqrt{2\Gamma_\phi}\,\bm x^{\mathsf T}\mathsf K\bm x\,dW .
  \end{aligned}
\end{equation*}
For antisymmetric $\mathsf K$, $\mathsf K^{\mathsf T}\mathsf K=-\mathsf K^2$ and
$\bm x^{\mathsf T}\mathsf K\bm x=0$, so both terms vanish on every trajectory.

\paragraph{Collective dephasing.}
The noise $\xi$ is independent of the local dephasing and decay increments. Since
$\mathcal L^{C}_{\rm deph}\rho=\Gamma_\phi^{C}(-i[S^z,\cdot\,])^2\rho$, its matrix on
a cluster is $\Gamma_\phi^{C}(\mathsf K^z_C)^2
=\Gamma_\phi^{C}\sum_{\nu\in C}(\mathsf K^z_\nu)^2
+2\Gamma_\phi^{C}\sum_{\nu<\mu\in C}\mathsf K^z_\nu\mathsf K^z_\mu$, which is the drift
of Eq.~\eqref{eq:collective-ito}. For two clusters $C\neq C'$, It\^o's rule with the
shared increment gives
$d(\bm x_C\otimes\bm x_{C'})\ni2\Gamma_\phi^{C}\,(\mathsf K^z_C\bm x_C)\otimes(\mathsf K^z_{C'}\bm x_{C'})\,dt$,
which is the cross term of
$\Gamma_\phi^{C}(\mathsf K^z_C\otimes\mathbb 1+\mathbb 1\otimes\mathsf K^z_{C'})^2$, the
matrix of $\mathcal L^{C}_{\rm deph}$ on $C\cup C'$. Without mean-field coupling, the
averaged products therefore follow the exact joint dynamics. Because $\mathsf K^z_C$
is antisymmetric, Eq.~\eqref{eq:collective-ito} conserves $|\bm x_C|^2$ on every
trajectory.

\paragraph{Decay: the five properties.}
\emph{Properties 1 and 2.} The mean follows from $\mathsf a_\downarrow=\mathsf d_\downarrow$.
The It\^o correction of $\sqrt\Gamma\,\mathsf K^z\circ dW^\perp$ is precisely the
transverse drift $-\frac\Gamma2s^{x,y}$, so the transverse part is a Stratonovich
rotation and $d[(s^x)^2+(s^y)^2]=0$.

\emph{Properties 3 and 4.} With $u=s^z+1$, the longitudinal equation is
$du=-\Gamma u\,dt+\sqrt\Gamma u\,dW^z$, a geometric Brownian motion with solution
$u(t)=u(0)\exp[-\frac32\Gamma t+\sqrt\Gamma W^z(t)]$. It\^o's rule gives
$d(u^2)=-\Gamma u^2dt+2\sqrt\Gamma u^2dW^z$, so
$\langle(s^z+1)^2\rangle(t)=\langle(s^z+1)^2\rangle(0)e^{-\Gamma t}$. Since
$(\sigma^z+\mathbb 1)^2=2(\sigma^z+\mathbb 1)$ and the discrete sampling satisfies
$\langle(s^z+1)^2\rangle(0)=2\langle s^z+1\rangle(0)$, this coincides with the
exact result. Similarly,
$d(s^z)^2=\Gamma(1-(s^z)^2)\,dt+2\sqrt\Gamma\,s^z(s^z+1)\,dW^z$, which gives
Eq.~\eqref{eq:length} and the closed equation
$d\langle(s^z)^2\rangle/dt=\Gamma(1-\langle(s^z)^2\rangle)$, whose solution with
$\langle(s^z)^2\rangle(0)=1$ is $\langle(s^z)^2\rangle\equiv1$. Eq.~\eqref{eq:length}
requires the amplitude $\sqrt\Gamma(s^z+1)$, linear in $s^z+1$. The square-root
amplitude $\sqrt{\Gamma(s^z+1)}$ of the main text of Ref.~\cite{Huber2022} gives
$\Gamma(s^z+1)(1-2s^z)$ instead and satisfies the condition only approximately.
With a coherent rotation $\Omega$ about $x$, $d\langle(s^z)^2\rangle/dt$ acquires
$2\Omega\langle s^ys^z\rangle$, which is nonzero because of Eq.~\eqref{eq:crosscorr},
and $\langle(s^z+1)^2\rangle$ couples to the other second moments. Properties 3
and 4 then hold only approximately, and $u$ is no longer a geometric Brownian
motion.

\emph{Property 5.} The parameter $c$ enters only through the mixed quadratic
variation of the same spin,
$\langle ds^y\,ds^z\rangle=c\,\Gamma\,s^x(s^z+1)\,dt$ and
$\langle ds^x\,ds^z\rangle=-c\,\Gamma\,s^y(s^z+1)\,dt$. It\^o's rule then gives
\begin{equation}
  \frac{d\langle s^as^z\rangle}{dt}=-\frac{3\Gamma}{2}\langle s^as^z\rangle
  -\Gamma\langle s^a\rangle+c\,(\dots),\qquad a=x,y,
  \label{eq:crosscorr}
\end{equation}
where the first two terms come from the drift. For $|{+x}\rangle$ and $c=0$,
$\langle s^xs^z\rangle=-(e^{-\Gamma t/2}-e^{-3\Gamma t/2})$. For the Stratonovich
drift, $\mathsf K^z\bm e_z=0$ and $\bm e_0^{\mathsf T}\mathsf K^z=\bm e_z^{\mathsf T}\mathsf K^z=0$,
so $\mathsf b^\perp\mathsf b^z=\mathsf b^z\mathsf b^\perp=0$, and the drift is
$-\frac32\Gamma u$ independently of $c$.

\paragraph{Relation to Appendix~C of Ref.~\cite{Huber2022}.} 
Appendix~C of Ref.~\cite{Huber2022} proposes an improved decay noise with two
independent increments $dW^{1,2}_\nu$.
In terms of $dW^\pm_\nu=(dW^1_\nu\pm dW^2_\nu)/\sqrt2$, its longitudinal noise is
$\sqrt\Gamma\,(s^z+1)\,dW^-$, as in Eq.~\eqref{eq:decay-ito}, whereas its transverse
noise, e.g.\ $-\sqrt{\Gamma/2}\,(s^y\,dW^++dW^-)$ for $s^x$, consists of a rotation
of strength $\sqrt{\Gamma/2}$ and an additive term that shares $dW^-$ with the
longitudinal noise. That process has a nonzero mixed quadratic variation
$\langle ds^{x,y}ds^z\rangle\propto\mp(s^z+1)$ and conserves the transverse length
only on average. The choice $c=0$ in Eq.~\eqref{eq:decay-ito} is a different
prescription: a pure random rotation transversally, which conserves
$(s^x)^2+(s^y)^2$ on every trajectory, and an independent longitudinal noise.

\paragraph{Pair-cluster equations.}
For a pair $C=\{\nu,\mu\}$ with local decay, the single-spin components
$x_{a0}\equiv\langle\sigma^a_\nu\otimes\mathbb 1_\mu\rangle$ obey
Eq.~\eqref{eq:decay-ito} with $1\to x_{00}=1$. The two-spin components acquire
drift and noise from both spins, for example
\begin{align*}
  dx_{xx}&=\Bigl[(\mathsf G_C\bm x)_{xx}-\Gamma x_{xx}\Bigr]dt\\
         &\quad-\sqrt\Gamma\,x_{yx}\,dW^\perp_\nu-\sqrt\Gamma\,x_{xy}\,dW^\perp_\mu ,\\
  dx_{zx}&=\Bigl[(\mathsf G_C\bm x)_{zx}-\Gamma(x_{zx}+x_{0x})-\tfrac\Gamma2x_{zx}\Bigr]dt\\
         &\quad+\sqrt\Gamma\,(x_{zx}+x_{0x})\,dW^z_\nu-\sqrt\Gamma\,x_{zy}\,dW^\perp_\mu .
\end{align*}
The 16 coupled equations are equivalent to Eq.~\eqref{eq:sde-general}.

\paragraph{Cluster length, Eq.~\eqref{eq:clusterlength}.}
Group the components of $\bm x_C$ into slices
$(x_{0_\nu\bar\mu},x_{x_\nu\bar\mu},x_{y_\nu\bar\mu},x_{z_\nu\bar\mu})$ that differ only on
site $\nu$. On each slice, decay of spin $\nu$ acts exactly like the single-spin
equations with $1\to x_{0_\nu\bar\mu}$. The transverse part is a rotation and
conserves the length. The longitudinal part gives
$d\,x_{z_\nu\bar\mu}^2=\Gamma(x_{0_\nu\bar\mu}^2-x_{z_\nu\bar\mu}^2)\,dt+\dots$. The
noises of different spins are independent and the drifts add, so the contributions
of all spins and slices add up to Eq.~\eqref{eq:clusterlength}. For a discrete
product phase point, $x_{z_\nu\bar\mu}=r^z_\nu x_{0_\nu\bar\mu}$ with $|r^z_\nu|=1$,
so the right-hand side vanishes initially. Without intracluster coupling or drive,
the cluster vector remains a product of independently evolving spins, each slice
satisfies $\langle(s^z_\nu)^2\rangle=1$, and the right-hand side vanishes for all
times.

\section{Quantum-jump unravelling}
\label{app:jump}
In this appendix, we provide the details of the quantum-jump unravelling of
Sec.~\ref{sec:dctwa-jump}: the splitting into no-jump and jump parts, the
normalized equations, the post-jump cluster state, the bias of the threshold rule
for negative rates, and the derivation of the signed-weight estimator,
Eq.~\eqref{eq:signed}.
\paragraph{Splitting the generator.}
Write $\diss[L]X=\mathcal J X+\mathcal L_0^{\rm diss}X$ with
$\mathcal JX=\gamma LXL^\dagger$ and $\mathcal L_0^{\rm diss}X=-\frac\gamma2\{L^\dagger L,X\}$.
For decay, $L^\dagger L=\frac12(\mathbb 1+\sigma^z)$, and the calculation of
App.~\ref{app:ptm} gives $\mathcal L_0^{\rm diss}(\mathbb 1)=-\frac\Gamma2(\mathbb 1+\sigma^z)$,
$\mathcal L_0^{\rm diss}(\sigma^z)=-\frac\Gamma2(\mathbb 1+\sigma^z)$, and
$\mathcal L_0^{\rm diss}(\sigma^{x,y})=-\frac\Gamma2\sigma^{x,y}$. This gives
$\mathsf n_\downarrow$, and $\mathsf j_\downarrow=\mathsf d_\downarrow-\mathsf n_\downarrow$
follows by subtraction. For dephasing, $L^\dagger L=\mathbb 1$, so
$\mathsf n_\phi=-\frac{\Gamma_\phi}2\mathbb 1_4$.
For pumping, $\sigma^-\leftrightarrow\sigma^+$ flips the sign of the off-diagonal
entries, $\mathsf n_\uparrow=-\frac{\gamma_\uparrow}{2}
\bigl(\begin{smallmatrix}1&0&0&-1\\0&1&0&0\\0&0&1&0\\-1&0&0&1\end{smallmatrix}\bigr)$.

\paragraph{Normalized equations.}
Between jumps, $\dot{\bm x}=\mathsf M\bm x$. With $\hat{\bm x}=\bm x/x_0$,
\begin{equation*}
  \dot{\hat{\bm x}}=\frac{\dot{\bm x}}{x_0}-\frac{\bm x\,\dot x_0}{x_0^2}
  =\mathsf M\hat{\bm x}-\hat{\bm x}\,(\mathsf M\hat{\bm x})_0 .
\end{equation*}
The first row of $\mathsf G_C$ vanishes, and the first row of $\mathsf N_\nu$ for decay
is $-\frac\Gamma2(\bm e_0+\bm e_{z_\nu})^{\mathsf T}$. Hence
$(\mathsf M\hat{\bm x})_0=-\sum_\nu\frac\Gamma2(1+\hat x_{z_\nu})=-\sum_\nu p^\downarrow_\nu$,
i.e., the norm decays at the total jump rate, as in Eq.~\eqref{eq:normalized}.

\paragraph{Post-jump state.}
Since $\sigma^-_\nu=|{\downarrow}\rangle\langle{\uparrow}|_\nu$,
$\sigma^-_\nu X\sigma^+_\nu=|{\downarrow}\rangle\langle{\uparrow}|X|{\uparrow}\rangle\langle{\downarrow}|$,
which is Eq.~\eqref{eq:postjump}. With $\langle{\uparrow}|\sigma^a|{\uparrow}\rangle=\delta_{a0}+\delta_{az}$,
the partial matrix element is
$\langle{\uparrow}|X|{\uparrow}\rangle=D_C^{-1}\sum_{\bar\mu}(x_{0_\nu\bar\mu}+x_{z_\nu\bar\mu})P_{\bar\mu}$.
In the normalization of Eq.~\eqref{eq:phasepoint} on the remaining
$n_C-1$ spins, its components are $\frac12(x_{0_\nu\bar\mu}+x_{z_\nu\bar\mu})$, with trace
$\frac12(x_0+x_{z_\nu})$. Dividing by the trace gives Eq.~\eqref{eq:conditional}.
The jump probability $p^\downarrow_\nu=\Gamma\Tr(\sigma^-X\sigma^+)/x_0=\frac\Gamma2(1+\hat x_{z_\nu})$
is the same trace multiplied by $\Gamma$.
Equivalently, $\mathsf J^\downarrow_\nu\hat{\bm x}/p^\downarrow_\nu$, with $\mathsf J$
the lifted $\mathsf j_\downarrow$, has components $y_{\bar\mu}$ for $\mu_\nu=0$,
$-y_{\bar\mu}$ for $\mu_\nu=z$, and zero otherwise, which is
$|{\downarrow}\rangle\langle{\downarrow}|\otimes Y$. Mixed components between
spin $\nu$ and the rest of the cluster are products, as they must be for a product
state. A pumping jump uses
$\sigma^+_\nu X\sigma^-_\nu=|{\uparrow}\rangle\langle{\uparrow}|\otimes\langle{\downarrow}|X|{\downarrow}\rangle$,
with $y_{\bar\mu}=(\hat x_{0_\nu\bar\mu}-\hat x_{z_\nu\bar\mu})/(1-\hat x_{z_\nu})$
and $r_\nu=(1,\pm1,\pm1,+1)$. The dephasing jump $\sigma^z_\nu X\sigma^z_\nu$ is
unitary, and its no-jump evolution only reduces the norm.

\paragraph{Collective dephasing.} 
The jump $S^zXS^z=\frac14\sum_{\nu\mu}\sigma^z_\nu X\sigma^z_\mu$ contains terms
with $\nu\in C$ and $\mu\in C'\neq C$, so the post-jump state is not a product over
clusters. Collective dephasing could instead be added to the jump unravelling as
the shared random unitary of Eq.~\eqref{eq:collective-ito}, a common stochastic
rotation of all clusters. We have not implemented this hybrid.

\paragraph{Bias of the threshold rule.} 
If some $p_k<0$, the integrated hazard $\Lambda(t)=\int^t\sum_kp_k$ is not
monotonic. A jump occurs at the first time $\Lambda$ exceeds the exponential
threshold, so the rule assigns the no-jump record the probability
$\exp[-\max_{t'\le t}\Lambda(t')]$ instead of $x_0(t)=\exp[-\Lambda(t)]$. For the
driven spin of Sec.~\ref{sec:dctwa-jump}, $s^z(t)=-\cos\Omega t+s^y\sin\Omega t$
between jumps (for $\Gamma\to0$), so phase points with $s^y=-1$ have negative
rates immediately and those with $s^y=+1$ later in the Rabi cycle, down to
$p^\downarrow=\frac\Gamma2(1-\sqrt2)$. The bias is therefore present even for
non-interacting driven spins.

\paragraph{Resampling is exact on average.}
The resampled spin has $\overline{\bm r_\nu}=(1,0,0,-1)$, which are the components of
$|{\downarrow}\rangle\langle{\downarrow}|=\frac12(\mathbb 1-\sigma^z)$. The average of
Eq.~\eqref{eq:resample} is therefore $\overline{\bm r_\nu}\otimes\bm y$, the components
of $|{\downarrow}\rangle\langle{\downarrow}|\otimes Y$, which is the exact post-jump
state. The resampling only adds zero-mean fluctuations in the transverse components
of the reset spin.

\paragraph{Signed weights, Eq.~\eqref{eq:signed}.}
This is importance sampling of the Dyson series. The exact contribution of a record
with no jump in $[0,t]$ has weight $x_0(t)=e^{-\int\sum_kp_k}$. Sampling with rate
$\lambda=\sum_k|p_k|$ produces this record with probability $e^{-\int\lambda}$. The
ratio of the two gives $W=e^{\int(\lambda-\sum_kp_k)}$, i.e.,
$d\ln W/dt=\lambda-\sum_kp_k$. A jump in channel $k$ contributes $p_k\,dt$ exactly,
and it is sampled with probability density $\lambda\cdot|p_k|/\lambda=|p_k|$, so
the weight is multiplied by $p_k/|p_k|={\rm sgn}(p_k)$. When all $p_k\ge0$,
$\lambda=\sum_kp_k$ and $W\equiv1$. 

\paragraph{Traceless jump outputs.} 
Near a time $t_0$ where $p_k$ crosses zero while $\mathcal J_kX\neq0$, a jump is
proposed with density $|p_k|\propto|t-t_0|$, whereas the reset state
$\mathcal J_kX/p_k$ grows as $|t-t_0|^{-1}$. The second moment of the estimator
then contains $\int dt\,|t-t_0|^{-1}$, which diverges logarithmically; the mean is
unaffected because the crossings have measure zero. The divergence is removed by
any proposal rate that vanishes only where $\mathcal J_kX=0$, e.g., a norm of the
vector $\mathsf J_k\bm x$, combined with an unnormalized reset. We have not
implemented this variant.

\bibliography{refs}

@article{Sieberer2016,
 title = {Keldysh field theory for driven open quantum systems},
  volume = {79},
  ISSN = {1361-6633},
  url = {http://dx.doi.org/10.1088/0034-4885/79/9/096001},
  DOI = {10.1088/0034-4885/79/9/096001},
  number = {9},
  journal = {Reports on Progress in Physics},
  publisher = {IOP Publishing},
  author = {Sieberer,  L M and Buchhold,  M and Diehl,  S},
  year = {2016},
  month = Aug,
  pages = {096001}
}

@article{Sieberer2025,
  title = {Universality in driven open quantum matter},
  author = {Sieberer, Lukas M. and Buchhold, Michael and Marino, Jamir and Diehl, Sebastian},
  journal = {Rev. Mod. Phys.},
  volume = {97},
  issue = {2},
  pages = {025004},
  numpages = {66},
  year = {2025},
  month = {Jun},
  publisher = {American Physical Society},
  doi = {10.1103/RevModPhys.97.025004},
  url = {https://link.aps.org/doi/10.1103/RevModPhys.97.025004}
}

@article{Fazio2025,
  title = {Many-body open quantum systems},
  ISSN = {2590-1990},
  url = {http://dx.doi.org/10.21468/SciPostPhysLectNotes.99},
  DOI = {10.21468/scipostphyslectnotes.99},
  journal = {SciPost Physics Lecture Notes},
  publisher = {Stichting SciPost},
  author = {Fazio,  Rosario and Keeling,  Jonathan and Mazza,  Leonardo and Schirò,  Marco},
  year = {2025},
  month = Aug 
}

@article{Altman2021,
  title = {Quantum Simulators: Architectures and Opportunities},
  volume = {2},
  ISSN = {2691-3399},
  url = {http://dx.doi.org/10.1103/PRXQuantum.2.017003},
  DOI = {10.1103/prxquantum.2.017003},
  number = {1},
  journal = {PRX Quantum},
  publisher = {American Physical Society (APS)},
  author = {Altman,  Ehud and Brown,  Kenneth R. and Carleo,  Giuseppe and Carr,  Lincoln D. and Demler,  Eugene and Chin,  Cheng and DeMarco,  Brian and Economou,  Sophia E. and Eriksson,  Mark A. and Fu,  Kai-Mei C. and Greiner,  Markus and Hazzard,  Kaden R.A. and Hulet,  Randall G. and Kollár,  Alicia J. and Lev,  Benjamin L. and Lukin,  Mikhail D. and Ma,  Ruichao and Mi,  Xiao and Misra,  Shashank and Monroe,  Christopher and Murch,  Kater and Nazario,  Zaira and Ni,  Kang-Kuen and Potter,  Andrew C. and Roushan,  Pedram and Saffman,  Mark and Schleier-Smith,  Monika and Siddiqi,  Irfan and Simmonds,  Raymond and Singh,  Meenakshi and Spielman,  I.B. and Temme,  Kristan and Weiss,  David S. and Vučković,  Jelena and Vuletić,  Vladan and Ye,  Jun and Zwierlein,  Martin},
  year = {2021},
  month = Feb 
}

@article{Degen2017,
  title = {Quantum sensing},
  author = {Degen, C. L. and Reinhard, F. and Cappellaro, P.},
  journal = {Rev. Mod. Phys.},
  volume = {89},
  issue = {3},
  pages = {035002},
  numpages = {39},
  year = {2017},
  month = {Jul},
  publisher = {American Physical Society},
  doi = {10.1103/RevModPhys.89.035002},
  url = {https://link.aps.org/doi/10.1103/RevModPhys.89.035002}
}

@article{Poyatos1996,
  title = {Quantum Reservoir Engineering with Laser Cooled Trapped Ions},
  author = {Poyatos, J. F. and Cirac, J. I. and Zoller, P.},
  journal = {Phys. Rev. Lett.},
  volume = {77},
  issue = {23},
  pages = {4728--4731},
  numpages = {0},
  year = {1996},
  month = {Dec},
  publisher = {American Physical Society},
  doi = {10.1103/PhysRevLett.77.4728},
  url = {https://link.aps.org/doi/10.1103/PhysRevLett.77.4728}
}

@article{Kraus2008,
  title = {Preparation of entangled states by quantum Markov processes},
  author = {Kraus, B. and B{\"u}chler, H. P. and Diehl, S. and Kantian, A. and Micheli, A. and Zoller, P.},
  journal = {Phys. Rev. A},
  volume = {78},
  issue = {4},
  pages = {042307},
  numpages = {9},
  year = {2008},
  month = {Oct},
  publisher = {American Physical Society},
  doi = {10.1103/PhysRevA.78.042307},
  url = {https://link.aps.org/doi/10.1103/PhysRevA.78.042307}
}

@article{Diehl2008,
  title = {Quantum states and phases in driven open quantum systems with cold atoms},
  volume = {4},
  ISSN = {1745-2481},
  url = {http://dx.doi.org/10.1038/nphys1073},
  DOI = {10.1038/nphys1073},
  number = {11},
  journal = {Nature Physics},
  publisher = {Springer Science and Business Media LLC},
  author = {Diehl,  S. and Micheli,  A. and Kantian,  A. and Kraus,  B. and B\"{u}chler,  H. P. and Zoller,  P.},
  year = {2008},
  month = sep,
  pages = {878–883}
}

@article{Verstraete2009,
  title = {Quantum computation and quantum-state engineering driven by dissipation},
  volume = {5},
  ISSN = {1745-2481},
  url = {http://dx.doi.org/10.1038/nphys1342},
  DOI = {10.1038/nphys1342},
  number = {9},
  journal = {Nature Physics},
  publisher = {Springer Science and Business Media LLC},
  author = {Verstraete,  Frank and Wolf,  Michael M. and Ignacio Cirac,  J.},
  year = {2009},
  month = jul,
  pages = {633–636}
}

@article{Krauter2011,
  title = {Entanglement Generated by Dissipation and Steady State Entanglement of Two Macroscopic Objects},
  author = {Krauter, Hanna and Muschik, Christine A. and Jensen, Kasper and Wasilewski, Wojciech and Petersen, Jonas M. and Cirac, J. Ignacio and Polzik, Eugene S.},
  journal = {Phys. Rev. Lett.},
  volume = {107},
  issue = {8},
  pages = {080503},
  numpages = {5},
  year = {2011},
  month = {Aug},
  publisher = {American Physical Society},
  doi = {10.1103/PhysRevLett.107.080503},
  url = {https://link.aps.org/doi/10.1103/PhysRevLett.107.080503}
}

@article{Barreiro2011,
  title = {An open-system quantum simulator with trapped ions},
  volume = {470},
  ISSN = {1476-4687},
  url = {http://dx.doi.org/10.1038/nature09801},
  DOI = {10.1038/nature09801},
  number = {7335},
  journal = {Nature},
  publisher = {Springer Science and Business Media LLC},
  author = {Barreiro,  Julio T. and M\"{u}ller,  Markus and Schindler,  Philipp and Nigg,  Daniel and Monz,  Thomas and Chwalla,  Michael and Hennrich,  Markus and Roos,  Christian F. and Zoller,  Peter and Blatt,  Rainer},
  year = {2011},
  month = Feb,
  pages = {486–491}
}

@article{Diehl2011,
  title = {Topology by dissipation in atomic quantum wires},
  volume = {7},
  ISSN = {1745-2481},
  url = {http://dx.doi.org/10.1038/nphys2106},
  DOI = {10.1038/nphys2106},
  number = {12},
  journal = {Nature Physics},
  publisher = {Springer Science and Business Media LLC},
  author = {Diehl,  Sebastian and Rico,  Enrique and Baranov,  Mikhail A. and Zoller,  Peter},
  year = {2011},
  month = Oct,
  pages = {971–977}
}

@article{Lee2013,
  title = {Unconventional Magnetism via Optical Pumping of Interacting Spin Systems},
  author = {Lee, Tony E. and Gopalakrishnan, Sarang and Lukin, Mikhail D.},
  journal = {Phys. Rev. Lett.},
  volume = {110},
  issue = {25},
  pages = {257204},
  numpages = {5},
  year = {2013},
  month = {Jun},
  publisher = {American Physical Society},
  doi = {10.1103/PhysRevLett.110.257204},
  url = {https://link.aps.org/doi/10.1103/PhysRevLett.110.257204}
}

@article{Anderson1958,
  title = {Absence of Diffusion in Certain Random Lattices},
  author = {Anderson, P. W.},
  journal = {Phys. Rev.},
  volume = {109},
  issue = {5},
  pages = {1492--1505},
  numpages = {0},
  year = {1958},
  month = {Mar},
  publisher = {American Physical Society},
  doi = {10.1103/PhysRev.109.1492},
  url = {https://link.aps.org/doi/10.1103/PhysRev.109.1492}
}

@article{MOTT1976,
  doi = {10.1051/jphyscol:1976453},
  url = {https://doi.org/10.1051/jphyscol:1976453},
  year = {1976},
  month = oct,
  publisher = {{EDP} Sciences},
  volume = {37},
  number = {C4},
  pages = {C4--301--C4--306},
  author = {N. F. Mott},
  title = {Impurity band conduction. Experiment and theory the metal-insulator transition in an impurity band.},
  journal = {Le Journal de Physique Colloques}
}

@article{Sharma2013,
  title = {Nonequilibrium Quantum Magnetism in a Dipolar Lattice Gas},
  author = {de Paz, A. and Sharma, A. and Chotia, A. and Mar\'echal, E. and Huckans, J. H. and Pedri, P. and Santos, L. and Gorceix, O. and Vernac, L. and Laburthe-Tolra, B.},
  journal = {Phys. Rev. Lett.},
  volume = {111},
  issue = {18},
  pages = {185305},
  numpages = {5},
  year = {2013},
  month = {Oct},
  publisher = {American Physical Society},
  doi = {10.1103/PhysRevLett.111.185305},
  url = {https://link.aps.org/doi/10.1103/PhysRevLett.111.185305}
}

@article{Yan2013,
  doi = {10.1038/nature12483},
  url = {https://doi.org/10.1038/nature12483},
  year = {2013},
  month = sep,
  publisher = {Springer Science and Business Media {LLC}},
  volume = {501},
  number = {7468},
  pages = {521--525},
  author = {Bo Yan and Steven A. Moses and Bryce Gadway and Jacob P. Covey and Kaden R. A. Hazzard and Ana Maria Rey and Deborah S. Jin and Jun Ye},
  title = {Observation of dipolar spin-exchange interactions with lattice-confined polar molecules},
  journal = {Nature}
}

@article{Zeiher2017,
  title = {Coherent Many-Body Spin Dynamics in a Long-Range Interacting Ising Chain},
  author = {Zeiher, Johannes and Choi, Jae-yoon and Rubio-Abadal, Antonio and Pohl, Thomas and van Bijnen, Rick and Bloch, Immanuel and Gross, Christian},
  journal = {Phys. Rev. X},
  volume = {7},
  issue = {4},
  pages = {041063},
  numpages = {6},
  year = {2017},
  month = {Dec},
  publisher = {American Physical Society},
  doi = {10.1103/PhysRevX.7.041063},
  url = {https://link.aps.org/doi/10.1103/PhysRevX.7.041063}
}

@article{javad2020,
  title = {Entanglement properties of disordered quantum spin chains with long-range antiferromagnetic interactions},
  author = {Mohdeb, Y. and Vahedi, J. and Moure, N. and Roshani, A. and Lee, Hyun-Yong and Bhatt, R. N. and Kettemann, Stefan and Haas, Stephan},
  journal = {Phys. Rev. B},
  volume = {102},
  issue = {21},
  pages = {214201},
  numpages = {21},
  year = {2020},
  month = {Dec},
  publisher = {American Physical Society},
  doi = {10.1103/PhysRevB.102.214201},
  url = {https://link.aps.org/doi/10.1103/PhysRevB.102.214201}
}

@article{javad2022,
  title = {Excited-eigenstate entanglement properties of XX spin chains with random long-range interactions},
  author = {Mohdeb, Y. and Vahedi, J. and Kettemann, S.},
  journal = {Phys. Rev. B},
  volume = {106},
  issue = {10},
  pages = {104201},
  numpages = {11},
  year = {2022},
  month = {Sep},
  publisher = {American Physical Society},
  doi = {10.1103/PhysRevB.106.104201},
  url = {https://link.aps.org/doi/10.1103/PhysRevB.106.104201}
}

@article{javad2023,
  title = {Global quench dynamics and the growth of entanglement entropy in disordered spin chains with tunable range interactions},
  author = {Mohdeb, Y. and Vahedi, J. and Bhatt, R. N. and Haas, S. and Kettemann, S.},
  journal = {Phys. Rev. B},
  volume = {108},
  issue = {14},
  pages = {L140203},
  numpages = {5},
  year = {2023},
  month = {Oct},
  publisher = {American Physical Society},
  doi = {10.1103/PhysRevB.108.L140203},
  url = {https://link.aps.org/doi/10.1103/PhysRevB.108.L140203}
}

@article{KETTEMANN2023,
title = {Towards a comprehensive theory of metal–insulator transitions in doped semiconductors},
journal = {Annals of Physics},
volume = {456},
pages = {169306},
year = {2023},
issn = {0003-4916},
doi = {https://doi.org/10.1016/j.aop.2023.169306},
url = {https://www.sciencedirect.com/science/article/pii/S0003491623000921},
author = {S. Kettemann},
}

@article{schollwoeckDensitymatrixRenormalizationGroup2011,
  title = {The Density-Matrix Renormalization Group in the Age of Matrix Product States},
  author = {Schollwoeck, Ulrich},
  year = {2011},
  month = jan,
  journal = {Annals of Physics},
  volume = {326},
  number = {1},
  eprint = {1008.3477},
  primaryclass = {cond-mat},
  pages = {96--192},
  issn = {00034916},
  doi = {10.1016/j.aop.2010.09.012},
  urldate = {2024-04-03},
  langid = {english}
}

@article{Vidal2003,
  title = {Efficient Classical Simulation of Slightly Entangled Quantum Computations},
  author = {Vidal, Guifr\'e},
  journal = {Phys. Rev. Lett.},
  volume = {91},
  issue = {14},
  pages = {147902},
  numpages = {4},
  year = {2003},
  month = {Oct},
  publisher = {American Physical Society},
  doi = {10.1103/PhysRevLett.91.147902},
  url = {https://link.aps.org/doi/10.1103/PhysRevLett.91.147902}
}

@article{Zaletel2015,
  title = {Time-evolving a matrix product state with long-ranged interactions},
  author = {Zaletel, Michael P. and Mong, Roger S. K. and Karrasch, Christoph and Moore, Joel E. and Pollmann, Frank},
  journal = {Phys. Rev. B},
  volume = {91},
  issue = {16},
  pages = {165112},
  numpages = {8},
  year = {2015},
  month = {Apr},
  publisher = {American Physical Society},
  doi = {10.1103/PhysRevB.91.165112},
  url = {https://link.aps.org/doi/10.1103/PhysRevB.91.165112}
}

@article{Blakie2008,
  doi = {10.1080/00018730802564254},
  url = {https://doi.org/10.1080/00018730802564254},
  year = {2008},
  month = sep,
  publisher = {Informa {UK} Limited},
  volume = {57},
  number = {5},
  pages = {363--455},
  author = {P.B. Blakie{\textdagger} and A.S. Bradley{\textdagger} and M.J. Davis and R.J. Ballagh and C.W. Gardiner},
  title = {Dynamics and statistical mechanics of ultra-cold Bose gases using c-field techniques},
  journal = {Advances in Physics}
}

@article{Polkovnikov2010,
  doi = {10.1016/j.aop.2010.02.006},
  url = {https://doi.org/10.1016/j.aop.2010.02.006},
  year = {2010},
  month = aug,
  publisher = {Elsevier {BV}},
  volume = {325},
  number = {8},
  pages = {1790--1852},
  author = {Anatoli Polkovnikov},
  title = {Phase space representation of quantum dynamics},
  journal = {Annals of Physics}
}

@article{Wurtz2018,
  doi = {10.1016/j.aop.2018.06.001},
  url = {https://doi.org/10.1016/j.aop.2018.06.001},
  year = {2018},
  month = aug,
  publisher = {Elsevier {BV}},
  volume = {395},
  pages = {341--365},
  author = {Jonathan Wurtz and Anatoli Polkovnikov and Dries Sels},
  title = {Cluster truncated Wigner approximation in strongly interacting systems},
  journal = {Annals of Physics}
}

@article{Adrian2024,
  title = {Cluster truncated Wigner approximation for bond-disordered Heisenberg spin models},
  author = {Braemer, Adrian and Vahedi, Javad and G\"arttner, Martin},
  journal = {Phys. Rev. B},
  volume = {110},
  issue = {5},
  pages = {054204},
  numpages = {14},
  year = {2024},
  month = {Aug},
  publisher = {American Physical Society},
  doi = {10.1103/PhysRevB.110.054204},
  url = {https://link.aps.org/doi/10.1103/PhysRevB.110.054204}
}

@article{WOOTTERS19871,
title = {A Wigner-function formulation of finite-state quantum mechanics},
journal = {Annals of Physics},
volume = {176},
number = {1},
pages = {1-21},
year = {1987},
issn = {0003-4916},
doi = {https://doi.org/10.1016/0003-4916(87)90176-X},
url = {https://www.sciencedirect.com/science/article/pii/000349168790176X},
author = {William K Wootters}
}

@book{Carmichael1993,
  title = {An Open Systems Approach to Quantum Optics: Lectures Presented at the Université Libre de Bruxelles October 28 to November 4,  1991},
  ISBN = {9783540476207},
  ISSN = {0940-7677},
  url = {http://dx.doi.org/10.1007/978-3-540-47620-7},
  DOI = {10.1007/978-3-540-47620-7},
  journal = {Lecture Notes in Physics Monographs},
  publisher = {Springer Berlin Heidelberg},
  author = {Carmichael,  Howard},
  year = {1993}
}

@article{Wigner1932,
  title = {On the Quantum Correction For Thermodynamic Equilibrium},
  author = {Wigner, E.},
  journal = {Phys. Rev.},
  volume = {40},
  issue = {5},
  pages = {749--759},
  numpages = {0},
  year = {1932},
  month = {Jun},
  publisher = {American Physical Society},
  doi = {10.1103/PhysRev.40.749},
  url = {https://link.aps.org/doi/10.1103/PhysRev.40.749}
}

@ARTICLE{Moyal1949,
       author = {{Moyal}, J.~E. and {Bartlett}, M.~S.},
        title = "{Quantum mechanics as a statistical theory}",
      journal = {Proceedings of the Cambridge Philosophical Society},
         year = 1949,
        month = jan,
       volume = {45},
       number = {1},
        pages = {99},
          doi = {10.1017/S0305004100000487},
       adsurl = {https://ui.adsabs.harvard.edu/abs/1949PCPS...45...99M}
}

@book{Breuer2007,
    author = {Breuer, Heinz-Peter and Petruccione, Francesco},
    title = "{The Theory of Open Quantum Systems}",
    publisher = {Oxford University Press},
    year = {2007},
    month = {01},
    isbn = {9780199213900},
    doi = {10.1093/acprof:oso/9780199213900.001.0001},
    url = {https://doi.org/10.1093/acprof:oso/9780199213900.001.0001},
}

@article{Schachenmayer2015,
  title = {Many-Body Quantum Spin Dynamics with Monte Carlo Trajectories on a Discrete Phase Space},
  author = {Schachenmayer, J. and Pikovski, A. and Rey, A. M.},
  journal = {Phys. Rev. X},
  volume = {5},
  issue = {1},
  pages = {011022},
  numpages = {10},
  year = {2015},
  month = {Feb},
  publisher = {American Physical Society},
  doi = {10.1103/PhysRevX.5.011022},
  url = {https://link.aps.org/doi/10.1103/PhysRevX.5.011022}
}

@book{gardiner2000quantum,
    author = "C. W. Gardiner and P. Zoller",
    title = "Quantum Noise",
    publisher = "Springer",
    address = "Berlin",
    year = "2000"
}

@article{Singh2022,
  title = {Driven-Dissipative Criticality within the Discrete Truncated Wigner Approximation},
  author = {Singh, Vijay Pal and Weimer, Hendrik},
  journal = {Phys. Rev. Lett.},
  volume = {128},
  issue = {20},
  pages = {200602},
  numpages = {7},
  year = {2022},
  month = {May},
  publisher = {American Physical Society},
  doi = {10.1103/PhysRevLett.128.200602},
  url = {https://link.aps.org/doi/10.1103/PhysRevLett.128.200602}
}

@article{Mink2022,
  title = {Hybrid discrete-continuous truncated Wigner approximation for driven, dissipative spin systems},
  author = {Mink, Christopher D. and Petrosyan, David and Fleischhauer, Michael},
  journal = {Phys. Rev. Res.},
  volume = {4},
  issue = {4},
  pages = {043136},
  numpages = {14},
  year = {2022},
  month = {Nov},
  publisher = {American Physical Society},
  doi = {10.1103/PhysRevResearch.4.043136},
  url = {https://link.aps.org/doi/10.1103/PhysRevResearch.4.043136}
}

@article{Nagao2022,
  title = {Discrete-phase-space method for driven-dissipative dynamics of strongly interacting bosons in optical lattices},
  author = {Nagao, Kazuma and Danshita, Ippei and Yunoki, Seiji},
  journal = {Phys. Rev. A},
  volume = {110},
  issue = {6},
  pages = {063310},
  numpages = {19},
  year = {2024},
  month = {Dec},
  publisher = {American Physical Society},
  doi = {10.1103/PhysRevA.110.063310},
  url = {https://link.aps.org/doi/10.1103/PhysRevA.110.063310}
}

@article{Huber2022,
  title = {Realistic simulations of spin squeezing and cooperative coupling effects in large ensembles of interacting two-level systems},
  author = {Huber, Julian and Rey, Ana Maria and Rabl, Peter},
  journal = {Phys. Rev. A},
  volume = {105},
  issue = {1},
  pages = {013716},
  numpages = {14},
  year = {2022},
  month = {Jan},
  publisher = {American Physical Society},
  doi = {10.1103/PhysRevA.105.013716},
  url = {https://link.aps.org/doi/10.1103/PhysRevA.105.013716}
}

@article{Gorini1976,
  title = {On the generators of quantum dynamical semigroups},
  volume = {48},
  ISSN = {1432-0916},
  url = {http://dx.doi.org/10.1007/BF01608499},
  DOI = {10.1007/bf01608499},
  number = {2},
  journal = {Communications in Mathematical Physics},
  publisher = {Springer Science and Business Media LLC},
  author = {Lindblad,  G.},
  year = {1976},
  month = jun,
  pages = {119–130}
}

@article{Dalibard1992,
  title = {Wave-function approach to dissipative processes in quantum optics},
  author = {Dalibard, Jean and Castin, Yvan and M{\o{}}lmer, Klaus},
  journal = {Phys. Rev. Lett.},
  volume = {68},
  issue = {5},
  pages = {580--583},
  numpages = {0},
  year = {1992},
  month = {Feb},
  publisher = {American Physical Society},
  doi = {10.1103/PhysRevLett.68.580},
  url = {https://link.aps.org/doi/10.1103/PhysRevLett.68.580}
}

@article{Dum1992,
  title = {Monte Carlo simulation of the atomic master equation for spontaneous emission},
  author = {Dum, R. and Zoller, P. and Ritsch, H.},
  journal = {Phys. Rev. A},
  volume = {45},
  issue = {7},
  pages = {4879--4887},
  numpages = {0},
  year = {1992},
  month = {Apr},
  publisher = {American Physical Society},
  doi = {10.1103/PhysRevA.45.4879},
  url = {https://link.aps.org/doi/10.1103/PhysRevA.45.4879}
}

@article{Molmer1993,
  title = {Monte Carlo wave-function method in quantum optics},
  volume = {10},
  ISSN = {1520-8540},
  url = {http://dx.doi.org/10.1364/JOSAB.10.000524},
  DOI = {10.1364/josab.10.000524},
  number = {3},
  journal = {Journal of the Optical Society of America B},
  publisher = {Optica Publishing Group},
  author = {Mølmer,  Klaus and Castin,  Yvan and Dalibard,  Jean},
  year = {1993},
  month = Mar,
  pages = {524}
}

@article{Plenio1998,
  title = {The quantum-jump approach to dissipative dynamics in quantum optics},
  author = {Plenio, M. B. and Knight, P. L.},
  journal = {Rev. Mod. Phys.},
  volume = {70},
  issue = {1},
  pages = {101--144},
  numpages = {0},
  year = {1998},
  month = {Jan},
  publisher = {American Physical Society},
  doi = {10.1103/RevModPhys.70.101},
  url = {https://link.aps.org/doi/10.1103/RevModPhys.70.101}
}

@article{Daley2014,
  title = {Quantum trajectories and open many-body quantum systems},
  volume = {63},
  ISSN = {1460-6976},
  url = {http://dx.doi.org/10.1080/00018732.2014.933502},
  DOI = {10.1080/00018732.2014.933502},
  number = {2},
  journal = {Advances in Physics},
  publisher = {Informa UK Limited},
  author = {Daley,  Andrew J.},
  year = {2014},
  month = Mar,
  pages = {77–149}
}

@article{Weimer2021,
  title = {Simulation methods for open quantum many-body systems},
  author = {Weimer, Hendrik and Kshetrimayum, Augustine and Or{\'u}s, Rom{\'a}n},
  journal = {Rev. Mod. Phys.},
  volume = {93},
  issue = {1},
  pages = {015008},
  numpages = {24},
  year = {2021},
  month = {Mar},
  publisher = {American Physical Society},
  doi = {10.1103/RevModPhys.93.015008},
  url = {https://link.aps.org/doi/10.1103/RevModPhys.93.015008}
}

@article{Jin2016,
  title = {Cluster Mean-Field Approach to the Steady-State Phase Diagram of Dissipative Spin Systems},
  author = {Jin, Jiasen and Biella, Alberto and Viyuela, Oscar and Mazza, Leonardo and Keeling, Jonathan and Fazio, Rosario and Rossini, Davide},
  journal = {Phys. Rev. X},
  volume = {6},
  issue = {3},
  pages = {031011},
  numpages = {18},
  year = {2016},
  month = {Jul},
  publisher = {American Physical Society},
  doi = {10.1103/PhysRevX.6.031011},
  url = {https://link.aps.org/doi/10.1103/PhysRevX.6.031011}
}

@article{Steel1998,
  title = {Dynamical quantum noise in trapped Bose-Einstein condensates},
  author = {Steel, M. J. and Olsen, M. K. and Plimak, L. I. and Drummond, P. D. and Tan, S. M. and Collett, M. J. and Walls, D. F. and Graham, R.},
  journal = {Phys. Rev. A},
  volume = {58},
  issue = {6},
  pages = {4824--4835},
  numpages = {0},
  year = {1998},
  month = {Dec},
  publisher = {American Physical Society},
  doi = {10.1103/PhysRevA.58.4824},
  url = {https://link.aps.org/doi/10.1103/PhysRevA.58.4824}
}

@article{Sinatra2002,
  title = {The truncated Wigner method for Bose-condensed gases: limits of validity and applications},
  volume = {35},
  ISSN = {0953-4075},
  url = {http://dx.doi.org/10.1088/0953-4075/35/17/301},
  DOI = {10.1088/0953-4075/35/17/301},
  number = {17},
  journal = {Journal of Physics B: Atomic,  Molecular and Optical Physics},
  publisher = {IOP Publishing},
  author = {Sinatra,  Alice and Lobo,  Carlos and Castin,  Yvan},
  year = {2002},
  month = Aug,
  pages = {3599–3631}
}

@article{Carusotto2013,
  title = {Quantum fluids of light},
  author = {Carusotto, Iacopo and Ciuti, Cristiano},
  journal = {Rev. Mod. Phys.},
  volume = {85},
  issue = {1},
  pages = {299--366},
  numpages = {0},
  year = {2013},
  month = {Feb},
  publisher = {American Physical Society},
  doi = {10.1103/RevModPhys.85.299},
  url = {https://link.aps.org/doi/10.1103/RevModPhys.85.299}
}

@article{Vicentini2018,
  title = {Critical slowing down in driven-dissipative Bose-Hubbard lattices},
  author = {Vicentini, Filippo and Minganti, Fabrizio and Rota, Riccardo and Orso, Giuliano and Ciuti, Cristiano},
  journal = {Phys. Rev. A},
  volume = {97},
  issue = {1},
  pages = {013853},
  numpages = {6},
  year = {2018},
  month = {Jan},
  publisher = {American Physical Society},
  doi = {10.1103/PhysRevA.97.013853},
  url = {https://link.aps.org/doi/10.1103/PhysRevA.97.013853}
}

@article{Huber2021,
  title = {Phase-space methods for simulating the dissipative many-body dynamics of collective spin systems},
  volume = {10},
  ISSN = {2542-4653},
  url = {http://dx.doi.org/10.21468/SciPostPhys.10.2.045},
  DOI = {10.21468/scipostphys.10.2.045},
  number = {2},
  journal = {SciPost Physics},
  publisher = {Stichting SciPost},
  author = {Huber,  Julian and Kirton,  Peter and Rabl,  Peter},
  year = {2021},
  month = Feb 
}

@article{Mink2023,
  title = {Collective radiative interactions in the discrete truncated Wigner approximation},
  volume = {15},
  ISSN = {2542-4653},
  url = {http://dx.doi.org/10.21468/SciPostPhys.15.6.233},
  DOI = {10.21468/scipostphys.15.6.233},
  number = {6},
  journal = {SciPost Physics},
  publisher = {Stichting SciPost},
  author = {Mink,  Christopher D. and Fleischhauer,  Michael},
  year = {2023},
  month = Dec 
}

@article{Hosseinabadi2025,
  title = {User-Friendly Truncated Wigner Approximation for Dissipative Spin Dynamics},
  author = {Hosseinabadi, Hossein and Chelpanova, Oksana and Marino, Jamir},
  journal = {PRX Quantum},
  volume = {6},
  issue = {3},
  pages = {030344},
  numpages = {23},
  year = {2025},
  month = {Sep},
  publisher = {American Physical Society},
  doi = {10.1103/1wwv-k7hg},
  url = {https://link.aps.org/doi/10.1103/1wwv-k7hg}
}

@article{Verstraelen2023,
  title = {Quantum and Classical Correlations in Open Quantum Spin Lattices via Truncated-Cumulant Trajectories},
  author = {Verstraelen, Wouter and Huybrechts, Dolf and Roscilde, Tommaso and Wouters, Michiel},
  journal = {PRX Quantum},
  volume = {4},
  issue = {3},
  pages = {030304},
  numpages = {28},
  year = {2023},
  month = {Jul},
  publisher = {American Physical Society},
  doi = {10.1103/PRXQuantum.4.030304},
  url = {https://link.aps.org/doi/10.1103/PRXQuantum.4.030304}
}

@misc{Noel2026,
      title={Path integral approach to the truncated Wigner approximation of driven-dissipative spins}, 
      author={Viktoria Noel and Michael Fleischhauer and Igor Lesanovsky},
      year={2026},
      eprint={2607.26029},
      archivePrefix={arXiv},
      primaryClass={quant-ph},
      url={https://arxiv.org/abs/2607.26029}, 
}

\end{document}